\documentclass[sigplan,10pt,balance=false,nonacm]{acmart}

\usepackage{booktabs}
\usepackage{amsmath}
\usepackage{array}
\usepackage{xspace}
\usepackage{algorithm}
\usepackage{algpseudocode}

\setcopyright{none}
\renewcommand\footnotetextcopyrightpermission[1]{}
\newcommand{\system}{\textsc{ForkTide}\xspace}
\newcommand{\sharedaffinity}{\textsc{Shared affinity}\xspace}
\newcommand{\layoutpolicy}{\textsc{ForkTide Layout}\xspace}
\newcommand{\papertitle}{ForkTide: Lineage-Aware Placement for Branching Code-Agent Sandboxes}

\title{\papertitle}
\author{Qibin Gu}
\affiliation{%
  \institution{Nanjing Tech University}
  \city{Nanjing}
  \country{China}
}
\email{guqibin123@njtech.edu.cn}
\hypersetup{pdftitle={\papertitle},pdfauthor={Qibin Gu}}

\begin{document}
\pagestyle{plain}

\begin{abstract}
Parallel code-agent exploration spawns sibling sandboxes that share workspace ancestry and frequently issue expensive build, test, or patch operations together.
Co-locating siblings preserves parent state and avoids remote copies, yet funnels concurrent compilation, linking, and restores onto a single host's execution slots and storage queue; distributing siblings relieves that contention at the risk of redundant parent transfers.
\system resolves this tension by pairing an application-boundary incremental restore runtime with a contention-aware multi-stage placement planner.
A persistent per-host fork broker reconstructs immutable ancestor mappings so evicted and restored branches retain physical page sharing across sibling lifetimes.
Building on that sharing model, the planner prices lineage residency, empirically calibrated tool-width interference, and one-time remote parent transfers across consecutive stages, while an optional receiving-side reservation protects reactive cross-host moves when local demand races a transfer.

In native Linux calibration across 4,320 restores, eight restored siblings map 128~MiB of tracked state over just 44~MiB of distinct physical pages, achieving 15.03--27.73~ms cold batch readiness.
Across 40 GoogleTest, Python, and Git tasks on two cloud VMs with a 72~MiB per-host snapshot budget, \system advances the latency--transfer Pareto frontier under both recorded timing and live GPU inference (3,409 verified SSE tool releases).
Relative to fixed spreading, \system reduces device writes plus VPC snapshot bytes by 9.6\% (recorded) and 10.3\% (live GPU, 95\% CI $[-310,-232]$~MiB), with lower P95 point estimates (5.27\,s vs.\ 6.16\,s recorded; 6.73\,s vs.\ 7.50\,s live, CI $[-0.766,+0.034]$\,s).
Relative to ancestor-aware LRU and a shared-affinity placement ablation, \system reduces P95 latency by 36.5--45.5\% for 7.6--9.5\% additional bytes.
\end{abstract}

\ccsdesc[500]{Software and its engineering~Operating systems}
\ccsdesc[300]{Computer systems organization~Cloud computing}
\keywords{Agent sandboxes, checkpoint and restore, resource scheduling, copy-on-write}

\maketitle

\section{Introduction}
\label{sec:intro}

Code agents exploring repair or synthesis trees alternate between LLM inference and stateful workspace tools such as preprocessing, compilation, linking, unit testing, and version-control patching.
When an agent expands candidate branches in parallel—during beam search, tree search, or multi-candidate rollouts—each descendant requires an isolated writable workspace while still consuming state produced before the fork.
In a C++ build tree, for instance, an intermediate parent compiles object files that several descendants subsequently link and test; those descendants share the compiled object and source ancestry while generating distinct executables and test outcomes.

Recent sandbox runtimes accelerate checkpointing and live forking via filesystem layering, template caching, or workspace copy-on-write (CoW)~\cite{deltabox,bunshin,ttc}, while multiplexing frameworks optimize single-sandbox keep-alive and memory swapping~\cite{tidesand,agentzip,sandman}.
When parallel branches execute across multiple hosts, however, runtime scheduling couples three competing costs.
First, if eviction and restoration strip CoW page relationships, a scheduler that assumes post-restore sharing undercharges physical memory.
Second, even when co-located siblings fit logically within memory, overlapping inference turns often release their tool invocations together, saturating one host's execution slots, CPU caches, and disk write queue.
Third, blindly spreading every fork across nodes relieves local contention but repeatedly copies parent state even for lightweight stages where co-location is harmless.
Optimal placement therefore depends on lineage size, private growth across stages, execution-width interference, and where each parent already resides.

Consider a parameterized GoogleTest translation unit from our evaluation, whose compiled ancestry and private mapping together require 57~MiB per branch.
Under a 72~MiB snapshot budget per host, two siblings on that lineage require $40 + 2\cdot 17 = 74$~MiB: a host can keep at most one sibling resident at a time despite having four execution slots, serializing heavy compilation and linking across seconds.
Balanced branch counts alone miss which host already caches each parent, how concurrent tools amplify service latency, and how long branches occupy memory across consecutive phases.
By contrast, small Git workflows produce compact checkpoints and experience negligible contention, making repeated cross-host parent copies counterproductive.

We present \system, a sandbox runtime and scheduler that prices shared lineage memory and execution contention jointly across hosts.
Its design centers on two primary mechanisms supported by a race-safe migration primitive:
\begin{itemize}
  \item \textbf{Sharing-preserving restore (\S\ref{sec:restore}).} A persistent container broker holds immutable ancestor mappings via \texttt{fork} and restores evicted branches from compact, adapter-managed private checkpoints over a Unix socket, preserving physical ancestor sharing across sibling lifetimes.
  \item \textbf{Multi-stage contention-aware placement (\S\ref{sec:placement}).} Before each planning barrier, a global coordinator prices lineage residency, calibrated per-stage tool interference, batch serialization, and one-time remote parent copies across consecutive stages.
\end{itemize}
For workloads that encounter unexpected runtime skew, \system also provides a receiving-side reservation protocol (\S\ref{sec:lease}) that locks destination slots and memory against a reclaimable victim before transferring checkpoint bytes.

We evaluate \system through 4,320 local page-level restores and a matched two-VM cloud study covering 40 GoogleTest, \texttt{mpmath}, NetworkX, and Git tasks under both recorded timing and 3,409 live GPU-generated tool releases (\texttt{Qwen2.5-0.5B}).
Executing all four policies atop the identical sharing-preserving backend isolates scheduling effectiveness cleanly.
At 72~MiB per node, \system strictly reduces combined device writes and VPC snapshot traffic relative to fixed spreading—by 9.6\% (recorded) and 10.3\% (live GPU)—while delivering lower P95 point estimates (0.89\,s and 0.77\,s faster, with paired intervals spanning zero) and finishing faster on 27/40 recorded and 25/40 live tasks.
Compared with \textsc{Ancestor-LRU} and the \sharedaffinity placement ablation, \system cuts P95 latency by 36.5--45.5\% at 7.6--9.5\% byte overhead.
While proactive placement resolves contention upfront across all 80 sequential main runs without requiring a committed reactive migration, targeted two-node race and concurrent-overlap experiments confirm that the receiving lease suppresses futile mid-race copies before transmission.
More broadly, \system shows that elastic sandbox infrastructure for branching agents cannot treat fast restoration and cluster placement in isolation: physical sharing guarantees and phase-aligned contention pricing must be co-designed to convert fast checkpoints into cluster-level tail and byte reductions.

\section{Why Locality and Concurrency Interact}
\label{sec:motivation}

\begin{figure*}[t]
  \centering
  \includegraphics[width=\textwidth]{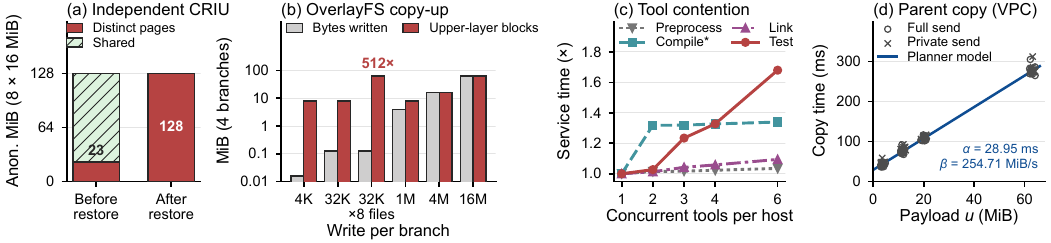}
  \Description{Four panels. Panel a: stacked bars for eight siblings with 16 MiB tracked regions; warm fork siblings occupy 23 MiB of distinct pages and share the rest, while after CRIU restore all 128 MiB are distinct. Panel b: log-scale bars of bytes written and OverlayFS upper-layer blocks for four branches; one page written in each of eight files allocates 64 MiB, 512 times the bytes written. Panel c: per-stage service time relative to one tool for widths 1 to 6; test grows to 1.68 times at width six, compile jumps to about 1.32 times at width two and stays flat, link and preprocess stay below 1.1 times. Panel d: copy time of 80 peer checkpoint transfers from 4 to 63 MiB, rising linearly from about 40 ms to about 280 ms, with the planner's linear model overlaid.}
  \caption{Empirical measurements motivating \system. (a)~Eight warm siblings with 16~MiB tracked regions occupy 23~MiB of distinct physical pages; after independent CRIU~3.17.1 restores on the same test workload, all 128~MiB become distinct. (b)~OverlayFS upper-layer block allocation across four branches versus logical bytes written per branch. (c)~Per-stage service time relative to a singleton run on one cloud host (three trials per width on each node; $^*$widths $>1$ alternate \texttt{-O0} and \texttt{-Og}, so compile ratios capture both flag mix and contention). (d)~Eighty verified VPC peer checkpoint transfers and the linear cost model used by the planner.}
  \label{fig:motivation}
\end{figure*}

Five empirical and structural characteristics of branching code-agent execution explain why sandbox systems must coordinate physical sharing with contention-aware placement.

\paragraph{Sharing requires a physical restore mechanism.}
Linux \texttt{fork} grants warm parent and child processes copy-on-write sharing, whereas restoring separate whole-process checkpoints materializes each branch's tracked pages independently.
In a local calibration with eight sibling processes each holding a 16~MiB tracked anonymous region, warm forks shared 105~MiB of physical memory (occupying only 23~MiB of distinct physical frames).
After independent CRIU~3.17.1 checkpoint and restore on that same test workload (\S\ref{sec:runtime-eval}), all 128~MiB of mapped memory occupied distinct physical frames (Figure~\ref{fig:motivation}a).
A scheduler that credits post-restore capacity with warm-fork sharing under such semantics will systematically underestimate physical residency.

\paragraph{Filesystem copy-up amplifies scattered writes.}
Filesystem layering exhibits a sharp write-amplification hazard.
On OverlayFS, modifying even a few bytes in an inherited file copies the entire file up to the branch's private upper layer~\cite{linux-overlayfs}.
In our isolation calibration, writing 32~KiB per branch scattered as one page across eight inherited files allocated roughly 64~MiB of upper-layer blocks across four branches—512$\times$ the logical modification (Figure~\ref{fig:motivation}b).
Transient compiler temporaries written to disk trigger analogous upper-layer amplification.
Practical sandboxes must therefore curb transient disk emissions and serialize compact, well-bounded application regions at tool boundaries.

\paragraph{Isolated restore speed is negated by execution contention.}
Even with fast restoration, co-locating too many active branches on one host degrades completion latency through slot saturation, memory pressure, and CPU/storage interference.
On our cloud hosts, median compilation batch time on a training translation unit rose from roughly 1.0\,s with one worker to 1.34--1.36\,s with six, while test execution scaled up to 1.68$\times$ its singleton latency at width six (Figure~\ref{fig:motivation}c).
In contrast, transferring a parent checkpoint over the VPC scales linearly with payload size at tens to hundreds of milliseconds ($\alpha=28.95$\,ms, $\beta=254.71$\,MiB/s; Figure~\ref{fig:motivation}d).
Effective placement must weigh that one-time transfer latency against multi-second concurrency penalties over subsequent stages.

\paragraph{Separate restore queues can halve cold batch latency.}
Co-locating siblings preserves warm physical sharing, yet forces parallel cold restores through one storage queue.
To isolate this queueing trade-off before adding cross-host transfers, we pin two Linux containers to disjoint six-core CPU groups on a single NVMe/ext4 host (128~MiB/s read cap and 512~MiB memory per cgroup) and issue eight pre-staged, independently checkpointed CRIU siblings per wave across eight matched trials in each page-cache regime (256 restores total).
Although each cold wave reads a median of 221.59~MiB under both layouts, splitting siblings evenly (4+4) leverages both cgroup read allocations in parallel and cuts cold batch readiness from 1,725.71 to 828.89~ms in 8/8 pairs (Table~\ref{tab:queue-probe}).
On warm \texttt{fork} children of the same workload, however, co-location occupies 23~MiB of distinct tracked pages versus 38~MiB when split, illustrating the exact cost of distribution: halving cold queue latency incurs 15~MiB of duplicated warm physical ancestry.

\begin{table}[t]
\centering
\caption{Median time until all eight CRIU restores reach tool execution, in milliseconds. Eight matched waves per cache condition.}
\label{tab:queue-probe}
\begin{tabular}{lrr}
\toprule
Image cache & One cgroup (8+0) & Two cgroups (4+4) \\
\midrule
Warm & 57.24 & 46.24 \\
Cold & 1,725.71 & 828.89 \\
\bottomrule
\end{tabular}
\end{table}

\paragraph{Beam barriers separate parent publication from child fan-out.}
Before a tree-search pruning barrier, admitted branches finish asynchronously and gate when the next generation begins.
At the barrier, only retained parents publish state for their descendants, and copying one retained parent to a remote host serves every child placed on that destination.
A phase-aware planner should therefore charge remote copies \emph{once per unique (parent, destination) pair} while accounting for each child's private residency and execution interference individually—avoiding double-counting while separating deliberate parent fan-out from reactive spillover.

\section{Overview and Interface}
\label{sec:overview}

\begin{figure}[t]
  \centering
  \includegraphics[width=\columnwidth]{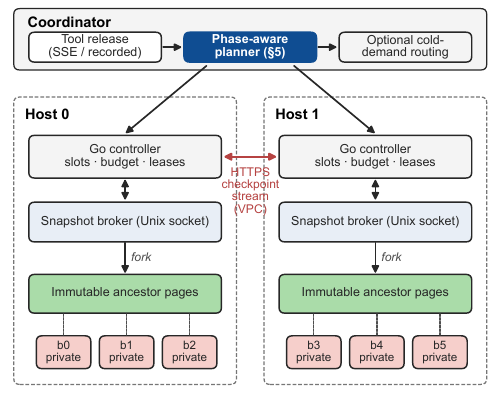}
  \Description{A coordinator box holds tool release from SSE or recorded timing, the phase-aware planner, and the demand router with leases. Below it, two host boxes each contain a Go controller tracking slots, budget, and leases, a snapshot broker reached over a Unix socket, an immutable ancestor mapping produced by fork, and three private branch regions that map the ancestor. The two Go controllers exchange checkpoints over an HTTPS stream on the VPC.}
  \caption{\system architecture and state paths. The coordinator assigns phases to hosts; per-host Go controllers enforce slots, budgets, and leases over a persistent Unix-socket broker while streaming checkpoints across nodes over authenticated VPC HTTPS.}
  \label{fig:overview}
\end{figure}

Figure~\ref{fig:overview} depicts \system's two-tier architecture.
A global \emph{coordinator} tracks active branch groups, their lineage dependencies, and tool-release triggers (either recorded offsets or live SSE tokens).
Before each phase, the coordinator invokes its placement planner (\S\ref{sec:placement}) to assign branches to hosts and determine initial warmth; upon tool arrival, its demand router checks whether live pressure favors a lease-protected cross-node migration (\S\ref{sec:lease}).

Each host runs a \emph{Go node controller} communicating with an in-container \emph{persistent snapshot broker} over a local Unix domain socket.
Keeping the broker resident avoids spawning a container client process per operation, cutting fixed cross-node transfer and dispatch overhead by 6.1$\times$, from 175.61\,ms to 28.95\,ms (Table~\ref{tab:ablations}).
The node controller enforces slot concurrency and tracked snapshot budgets behind an idempotent, scene-scoped REST contract (Table~\ref{tab:interface}): demand requests can adopt a matching in-flight speculative restore, polling \texttt{/demand} recovers cleanly from lost replies without duplicating work, and \texttt{/cancel} holds a scene's physical credit until the broker confirms process termination and cleanup.

\begin{table}[t]
\centering
\caption{Go control-plane contract. Paths are relative to \texttt{/v1/scenes/\{id\}}.}
\label{tab:interface}
\begin{tabular}{@{}>{\raggedright\arraybackslash}p{0.35\columnwidth}>{\raggedright\arraybackslash}p{0.59\columnwidth}@{}}
\toprule
Operation & State or admission guarantee \\
\midrule
\texttt{PUT}, \texttt{GET} & Register snapshot identity and footprint, or inspect scene state. \\
\texttt{PUT /forecast} & Apply a newer generation. An identical retry succeeds and a stale or conflicting generation is rejected. \\
\texttt{PUT /demand} & Bind one request ID, returning the existing request state on retries. \\
\texttt{POST /cancel} & Close the scene and release reservations after cleanup. \\
\texttt{PUT}\newline\texttt{/migration-lease} & Reserve capacity and a slot before copy. A verified transfer stages the lease, and demand admission commits it under the controller lock. \\
\bottomrule
\end{tabular}
\end{table}

\system checkpoints state at tool boundaries defined by workload adapters.
Our adapters cover four stages in GoogleTest (preprocessing, compilation, linking, and XML-verified test execution), multi-stage \texttt{pytest} workspace reconstruction in Python (\texttt{mpmath} and NetworkX), and staged patch/diff verification in Git.
Artifacts published by retained parents carry cryptographic digests verified across phase boundaries to guarantee equivalence between local and remote execution.

\section{Sharing-Preserving Checkpoint and Restore}
\label{sec:restore}

To prevent whole-process checkpoints from stripping page sharing upon eviction and reload, \system separates immutable ancestry mappings from mutable private branch state.

\paragraph{Host-local ancestor management.}
The single-threaded container broker holds immutable ancestor mappings in anonymous memory (\texttt{MAP\_PRIVATE\,|\,MAP\_ANONYMOUS}).
When restoring or deriving a branch, the broker invokes \texttt{fork} from the target ancestor mapping—allowing concurrent descendants to inherit identical physical frames—and loads only the branch's private checkpoint before re-entering the tool adapter.
Reference counting releases an ancestor mapping once its last live worker exits and rebuilds it on demand from persisted host storage (amortized once across all siblings in a batch) if a cold request arrives later.
Derived parent artifacts form compact incremental prefixes referencing the shared base image, leaving the base untouched on the host.

\paragraph{Snapshot memory accounting.}
For a set $G$ of live branches on a host, the Go controller tracks residency per unique registered snapshot identity.
Let $b$ denote a branch with private size $p_b$, and $a(b)$ denote its registered snapshot with shared ancestry size $s_a$.
The controller charges:
\begin{equation}
  M(G) = \sum_{b\in G} p_b
          + \sum_{a\in \{a(b): b\in G\}} s_a .
  \label{eq:resident}
\end{equation}
Distinct registered snapshots that physically share a root layer are accounted conservatively per snapshot identity, while OS page cache, broker overhead, and transient tool-process memory remain bounded by the surrounding container cgroup limit.
Decoupling tracked snapshot credits from the container cgroup ceiling lets the controller reclaim snapshot budget immediately upon checkpointing while still capturing real memory and cache interference from running tools.

\paragraph{Private checkpoints and remote publication.}
At clean tool boundaries, warm branches continuing locally retain resident state with zero disk writes.
Under capacity pressure, idle branches whose saved state remains clean are stopped without re-writing disk; modified private regions are flushed before releasing memory credits.
When a child executes remotely from its parent, the source exports a stopped checkpoint over authenticated VPC HTTPS carrying a signed manifest, the private region, and the ancestor layer \emph{only if} the receiver lacks a matching persisted ancestor.
The coordinator transfers each needed parent once per destination before dispatching children; cross-host derivations overlap while each host's broker lane serializes local publication.

\paragraph{Scope of application-boundary state.}
\system's checkpoint contract captures adapter-managed regions and the branch workspace, leveraging the natural stage boundaries of build, test, and Git workflows where each phase emits verifiable artifacts (object files, test binaries, or repository diffs) for descendants to load.
In contrast, general whole-OS checkpoint systems such as DeltaBox~\cite{deltabox} and whole-workspace fork runtimes such as BunshinRL~\cite{bunshin} target arbitrary kernel descriptors, open sockets, or mid-instruction execution streams.
Application-boundary checkpointing trades arbitrary process transparency for compact payloads and deterministic post-restore physical sharing across tool chains.

\section{Contention-Aware Multi-Stage Placement}
\label{sec:placement}

\system runs its placement planner before the initial tool stage and again at the parent-selection barrier, assigning each branch a host and an initial warmth flag across a two-stage lookahead horizon.

\paragraph{Calibrated service and footprint inputs.}
From disjoint training tasks, the planner fits the 90th percentile of per-stage tool service time and between-round private memory growth.
For compute-heavy C++ builds, stage priors are scaled by a monotone envelope of empirically measured concurrency factors (Figure~\ref{fig:motivation}c); lightweight Python and Git stages retain unit width factors.
Both stages incorporate the four-slot host execution limit and a pooled native restore cost model parameterized by batch width, maximum private footprint, and missing ancestor bytes.
To reflect multi-stage capacity pressure accurately, the driver sizes each registered mapping from the larger of its two planned private footprints and updates shared sizes using actual parent artifacts produced at the barrier.

\paragraph{Batch-level contention pricing.}
To score a candidate assignment $\{G_h\}$ across hosts, the planner orders branches by predicted arrival offset and greedily partitions each host's sequence into execution batches constrained by slot width, host budget $B_h$, and consecutive-stage overlap.
Each batch starts no earlier than its latest forecast arrival and the previous batch's predicted completion; when carried-over warm branches overflow $B_h$, the cost model evicts earlier warm branches in batch order and charges their checkpoint write-backs.
Each batch duration sums eviction write-backs $\widehat{W}_h$, missing ancestor reconstruction plus private restore, and width-scaled tool service across the two-stage horizon.
The planner separately evaluates full-group steady residency $M(G_h)$ so capacity shortfalls remain visible even when only part of a group starts warm.

Let $\widehat{T}_h$ denote the predicted makespan on host $h$, and $C$ denote the set of unique $(\text{parent}, \text{destination})$ remote copies required by the assignment.
Pricing a transfer of $u$ MiB as $\widehat{T}(u) = \alpha + u/\beta$ ($\alpha=28.95$\,ms, $\beta=254.71$\,MiB/s), the planner minimizes the lexicographic objective:
\begin{equation}
 \begin{aligned}
  \Bigl(
   \mathbf{1}[\exists h:\, M(G_h)>B_h],\;
   &\max_h \widehat{T}_h + \sum_{c\in C}\widehat{T}(u_c), \\
   &\sum_{c\in C} u_c,\;
   \sum_h \widehat{W}_h
  \Bigr),
 \end{aligned}
 \label{eq:obj}
\end{equation}
breaking ties by smaller peak host fan-out and balanced ordering.
Pricing remote copies once per unique destination enables \system to co-locate siblings whenever shared residency and parent locality fit comfortably within slot and I/O headroom, while automatically splitting groups across hosts whenever serialized tool or write-back contention outweighs transfer latency.

\begin{algorithm}[t]
\caption{Multi-stage batch scoring and placement}
\label{alg:placement}
\begin{algorithmic}[1]
\Require Footprints, arrivals $a$, parent hosts, budgets $B$, slots $w$, cost models
\State Order branches by $(a_i,i)$
\If{$H^G \leq 4096$}
  \State $\mathcal{P} \gets$ all $H^G$ assignments of $G$ branches to $H$ hosts
\Else
  \State $\mathcal{P} \gets$ round robin, parent-affine, memory greedy
\EndIf
\For{assignment $P \in \mathcal{P}$}
  \For{host group $G_h$ under $P$}
    \State $W \gets \varnothing$;\quad $\widehat T_h,\widehat W_h \gets 0,0$
    \For{batch $Q$ in greedy split of $G_h$ by $(w, B_h)$}
      \State $t \gets \max(\widehat T_h,\max_{i\in Q} a_i)$
      \State Evict oldest entries in $W$ until $W=\varnothing$ or $Q$ fits
      \State $e \gets$ checkpoint write-back cost of evictions
      \State $r \gets$ restore cost for $Q$ given surviving $W$
      \State $\widehat T_h \gets t + e + r +$ width-scaled stage time
      \State $\widehat W_h \gets \widehat W_h+e$;\quad $W \gets W \cup Q$
    \EndFor
  \EndFor
  \State Deduplicate remote parent copies by destination
  \State Score $P$ by Eq.~\eqref{eq:obj}
\EndFor
\State Choose the minimum-score assignment
\State Set warmth in arrival order under parent locality and $B$
\end{algorithmic}
\end{algorithm}

\paragraph{Bounded search and initial warmth.}
For our six-branch, two-host evaluation setting, Algorithm~\ref{alg:placement} exhaustively evaluates all $2^6 = 64$ assignments while memoizing host-group batch simulations across candidate layouts that share a host partition.
Beyond the 4,096-assignment threshold, the planner restricts evaluation to three deterministic candidates—arrival-ordered round robin, parent affinity, and memory-greedy balancing (placing the largest remaining branch on the host with lowest tracked occupancy)—keeping sub-6\,ms decision latency up to 64 branches and 16 hosts (\S\ref{sec:overhead}).
Initial warm flags are granted in forecast arrival order only when a branch's parent resides locally and its footprint fits within the residual host budget; thereafter, actual tool completions and cancellations drive asynchronous dispatch against live host counters.

\section{Receiving-Side Reservation}
\label{sec:lease}

When runtime skew or bursty arrivals stall a memory-blocked cold branch on one host, \system can migrate its demand to a peer node via a receiving-side reservation protocol (detailed with the sequence diagram in Supplementary Section~B).
Before streaming any checkpoint bytes, the coordinator queries both hosts' live pressure snapshots and acquires a short-lived \emph{receiving lease} on the destination, locking an execution slot and sufficient capacity (against at most one reclaimable idle victim) under the target scheduler lock while preserving admission rights for all earlier local requests.
The signed HTTPS transfer binds the checkpoint to that lease ID; upon verification, the destination transitions the lease from \texttt{reserved} to \texttt{staged} and atomically commits the demand before the source retires its copy, using an atomic cancel handler to resolve ambiguous acknowledgments or timeouts cleanly.
This pre-transfer reservation closes the time-of-check-to-time-of-use (TOCTOU) window between pressure sensing and byte arrival, preventing wasted cross-host copies when concurrent local work arrives mid-transfer.

\section{Evaluation Methodology}
\label{sec:eval}

Our evaluation examines four questions:
(1)~How much physical page sharing survives eviction and restoration within \system's application-boundary runtime?
(2)~How does contention-aware multi-stage placement perform end-to-end across diverse workloads under recorded timing and live LLM inference?
(3)~How effectively does the receiving lease protect cross-host migrations from mid-transfer races?
(4)~What overhead does the system add for scene management and larger placement problems?
Throughout, all byte metrics use $2^{20}$ bytes per MiB.

\subsection{Testbeds and Calibrations}
Local sharing microbenchmarks run inside isolated Debian~12 containers on Linux~5.15 backed by an ext4 scratch volume, paired with CRIU~3.17.1 for whole-process reference checks.
Each restore wave executes real text-search tools, verifies private state digests, extracts physical page frame numbers (PFNs) via Linux \texttt{pagemap}~\cite{linux-pagemap}, and records backing-file page-cache residency beforehand.

Distributed runs execute on two Tencent Cloud KVM VMs running Linux~5.15, each hosting a worker container pinned to 12 logical CPUs and an 8~GiB cgroup memory ceiling, with four execution slots and a 72~MiB tracked snapshot budget per node.
We select 72~MiB because it accommodates the heaviest standalone branch (57~MiB) and all Python/Git footprints (3--6~MiB), while placing the largest GoogleTest lineage in the exact regime where one sibling fits per host but two require 74~MiB—exposing capacity and contention trade-offs across the full 40-task cohort without excluding heavy tasks.
All four compared policies run the identical Go binary, persistent Unix-socket broker, pinned corpora, and GCC \texttt{-pipe} configuration.
Link parameters ($\alpha=28.95$\,ms, $\beta=254.71$\,MiB/s) are fitted from 80 verified 4--63~MiB VPC transfers, restore latencies from pooled native measurements, and GoogleTest width-contention ratios from three trials per width (1--6) on each cloud host.

\subsection{Workloads and Timing Regimes}
The evaluation cohort comprises 40 tasks across four software engineering families: 10 GoogleTest C++ translation units (peak branch footprint 57~MiB), 14 \texttt{mpmath}~1.3.0 and 12 NetworkX~3.1 Python \texttt{pytest} suites (3--6~MiB), and 4 Git patch/commit/diff verification workflows (3--6~MiB).
Six GoogleTest tasks and two Python tasks form a disjoint training set for fitting service priors, private growth, and contention ratios.
Each task executes two parent stages, synchronizes at a beam barrier where pruned branches are retired and retained parents derive descendants, and runs two child stages until the fixed winner clears verification and cancels competitors.
Fixing the tree topology, prescribed actions, and winning branch isolates sandbox scheduling cleanly from stochastic LLM search divergence.

Every policy is evaluated under two timing regimes:
\begin{itemize}
  \item \textbf{Recorded timing.} Tool requests preserve observed inference offsets anchored causally to predecessor tool completion or the stage barrier; slower restores delay downstream stages realistically.
  \item \textbf{Live GPU inference.} We serve Qwen2.5-0.5B-Instruct (Q4\_K\_M)~\cite{qwen} using llama.cpp~b6800 on an RTX~4060 Laptop GPU (two continuous-batching slots) over an SSH-forwarded SSE endpoint. Every eligible stage triggers a constrained-schema generation whose verified completion releases the tool demand, with dependent inference streams strictly anchored to prior tool completion.
\end{itemize}

\begin{table*}[t]
\centering
\caption{End-to-end dual-node results at a 72~MiB per-host snapshot budget across 40 matched tasks in each timing regime. Total bytes sum worker cgroup device writes and VPC snapshot request bodies.}
\label{tab:main}
\begin{tabular}{lrrrrrr}
\toprule
& \multicolumn{3}{c}{Recorded timing} & \multicolumn{3}{c}{Live GPU timing} \\
\cmidrule(lr){2-4}\cmidrule(lr){5-7}
Policy & P50 (s) & P95 (s) & Total (MiB) & P50 (s) & P95 (s) & Total (MiB) \\
\midrule
\system          & 1.45 & 5.27 & 2,358 & 2.98 & 6.73 & 2,346 \\
Fixed spread     & 1.49 & 6.16 & 2,608 & 3.05 & 7.50 & 2,614 \\
\sharedaffinity (ablation) & 2.20 & 9.34 & 2,158 & 3.35 & 10.94 & 2,144 \\
Ancestor-LRU     & 1.82 & 9.68 & 2,193 & 3.29 & 10.60 & 2,142 \\
\bottomrule
\end{tabular}
\end{table*}

\subsection{Controls, Ablations, and Statistical Metrics}
All policies use the same sharing-preserving runtime.
\textsc{Ancestor-LRU} prioritizes shared-ancestor retention and evicts the least-recently-used idle warm branch. \textsc{Fixed spread} deterministically alternates siblings across the two hosts.
\sharedaffinity is a placement ablation that replaces the multi-stage planner with shared-lineage bundling. It ranks warm bundles by forecast-weighted benefit per incremental MiB of residency, including expected I/O savings. For cold branches, it estimates restore and write-back costs from predicted arrivals. Its placement score excludes the width-dependent tool service costs in Eq.~\eqref{eq:obj}.

To isolate the effects of each mechanism separately, three controlled ablations vary budget headroom, transient write filtering, and pre-transfer reservation.
The four-budget GoogleTest sweep (run under the pre-\texttt{-pipe} compiler baseline) evaluates \layoutpolicy, which preserves contention-aware multi-stage placement and live pressure checks without a receiving lease.
Additional GoogleTest and stress ablations isolate GCC \texttt{-pipe} write avoidance and contrast staged-copy admission without reservation (\textsc{Unleased}) against \system's pre-transfer lease.

Task latency measures elapsed time from admission to verified winner completion. We report P50 and nearest-rank P95 (the 38th observation in ascending order out of 40 tasks) alongside combined cgroup device writes and VPC request bodies.
Paired 95\% confidence intervals use 2,000 bootstrap draws stratified by task family; because each arm executes once at the target setting, intervals quantify across-task mixture variation rather than repeated-run cloud jitter.

\section{Evaluation Results}
\label{sec:results}

\subsection{Physical Sharing Across Restore}
\label{sec:runtime-eval}

\begin{figure}[t]
  \centering
  \includegraphics[width=\columnwidth]{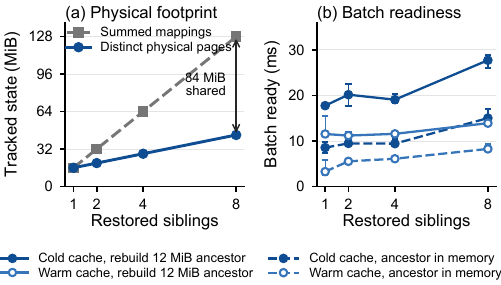}
  \Description{Two panels for the ForkTide adapter. Panel a compares its summed branch mappings with its measured distinct physical pages. At width eight these are 128 and 44 MiB. Panel b shows median batch readiness with interquartile bars across warm and cold conditions.}
  \caption{Application-boundary restore microbenchmarks. (a)~Summed virtual branch mappings versus distinct physical frames measured within \system (12~MiB shared ancestry plus 4~MiB private state per sibling). (b)~Median batch readiness latency from ancestry reconstruction until all branch states are ready (IQR over eight repeats; missing ancestry rebuilt once per batch).}
  \label{fig:restore}
\end{figure}

Across 4,320 verified local restores (1,152 waves varying restore width, private size, rebuilt ancestry, and page-cache residency), \system preserves physical page sharing across eviction and reload.
For eight restored siblings each mapping 12~MiB of ancestry and 4~MiB of private state (128~MiB summed virtual mappings), Linux \texttt{pagemap} measures only 44~MiB of distinct physical frames—reusing 84~MiB across siblings within the application-boundary mappings (Figure~\ref{fig:restore}a).
Multi-lineage lifecycle probes further confirm that newly restored branches inherit exact ancestor PFNs alongside active siblings, maintain CoW isolation under page-modification checks, and reconstruct shared layers cleanly from disk after the last resident reference exits.

Batch readiness also remains sub-30\,ms across restore widths and cache states (Figure~\ref{fig:restore}b and Table~\ref{tab:restore-width}): even with a cold page cache at width eight, all sibling states reach readiness in a median of 15.03~ms when the ancestor mapping is already resident and 27.73~ms when the broker reconstructs a 12~MiB ancestor mapping once per batch (+12.70~ms, amortized across all eight siblings).

\begin{table}[t]
\centering
\caption{Local batch readiness (ms) with 4~MiB private state per branch. Each entry is the median of eight repeats.}
\label{tab:restore-width}
\begin{tabular}{llrrrr}
\toprule
Image cache & Rebuilt & \multicolumn{4}{c}{Restore width} \\
\cmidrule(lr){3-6}
& ancestry & 1 & 2 & 4 & 8 \\
\midrule
Warm & 0 MiB  & 3.27 & 5.53 & 6.10 & 8.26 \\
Warm & 12 MiB & 11.53 & 11.18 & 11.56 & 13.90 \\
Cold & 0 MiB  & 8.54 & 9.47 & 9.41 & 15.03 \\
Cold & 12 MiB & 17.75 & 20.16 & 19.07 & 27.73 \\
\bottomrule
\end{tabular}
\end{table}

\subsection{End-to-End Latency and Transfer}

\begin{figure*}[t]
  \centering
  \includegraphics[width=\textwidth]{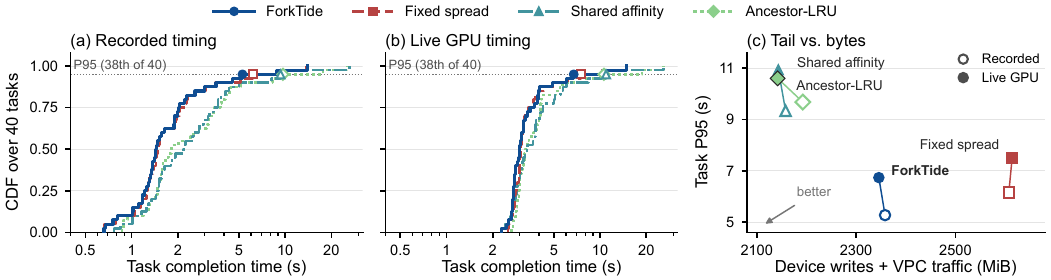}
  \Description{Three panels. Panels a and b: cumulative distributions of task completion time on a log axis for ForkTide, fixed spread, Shared affinity, and Ancestor-LRU, under recorded and live GPU timing. ForkTide and fixed spread nearly coincide and lie left of Shared affinity and Ancestor-LRU over most of the distribution. Markers at the 0.95 level show ForkTide's P95 at 5.27 s recorded and 6.73 s live, fixed spread at 6.16 s and 7.50 s, and Shared affinity and Ancestor-LRU between 9.3 and 10.9 s. Panel c: task P95 against device writes plus VPC traffic. ForkTide sits near 2,350 MiB with the lowest P95, fixed spread near 2,610 MiB with a higher P95, and Shared affinity and Ancestor-LRU near 2,140 to 2,190 MiB with P95 between 9.3 and 10.9 s.}
  \caption{End-to-end 40-task evaluation at a 72~MiB per-host budget. (a, b)~Cumulative task latency distributions (markers indicate nearest-rank P95). (c)~Latency--transfer Pareto frontier across recorded (hollow) and live GPU (filled) timing.}
  \label{fig:endtoend}
\end{figure*}

\begin{figure}[t]
  \centering
  \includegraphics[width=\columnwidth]{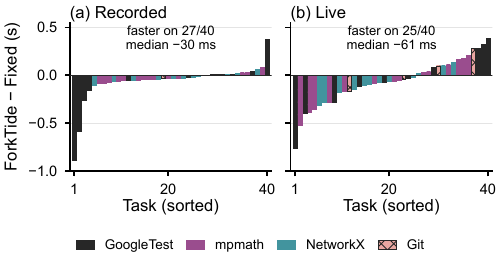}
  \Description{Two bar charts of the per-task completion-time difference between ForkTide and fixed spread, sorted from most negative to most positive and colored by task family. Under recorded timing ForkTide is faster on 27 of 40 tasks with a median difference of minus 30 ms; differences range from minus 0.89 s to plus 0.37 s, and the largest gains and the largest loss are GoogleTest tasks. Under live timing ForkTide is faster on 25 of 40 tasks with a median of minus 61 ms; differences range from minus 0.77 s to plus 0.39 s.}
  \caption{Per-task paired completion differences (\system minus \textsc{Fixed spread}), sorted within each timing regime. Negative values indicate faster completion under \system.}
  \label{fig:paired}
\end{figure}

\begin{figure}[t]
  \centering
  \includegraphics[width=\columnwidth]{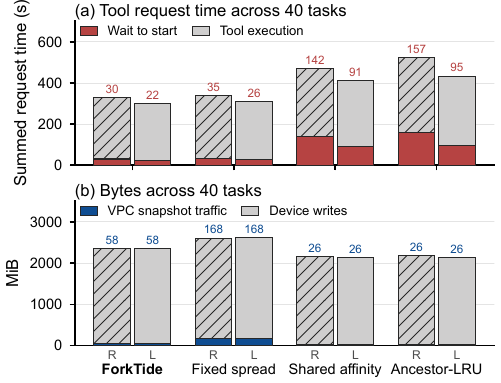}
  \Description{Two stacked bar charts with a recorded and a live bar per policy. Panel a: summed tool request time in seconds split into wait to start and tool execution. Wait totals are 30 and 22 s for ForkTide, 35 and 26 s for fixed spread, 142 and 91 s for Shared affinity, and 157 and 95 s for Ancestor-LRU; execution totals are also higher for Shared affinity and Ancestor-LRU. Panel b: total MiB split into VPC snapshot traffic and device writes. VPC traffic is 58 MiB for ForkTide, 168 MiB for fixed spread, and 26 MiB for Shared affinity and Ancestor-LRU in both regimes, on top of roughly 2,100 to 2,450 MiB of device writes.}
  \caption{Summed tool time and byte breakdown over 40 tasks (R: recorded, L: live GPU). (a)~Admission/restore wait versus tool execution time (labels show wait in seconds). (b)~VPC snapshot traffic (labels in MiB) atop cgroup device writes.}
  \label{fig:breakdown}
\end{figure}

All 320 task completions across the eight experimental arms pass output and digest verification, including 3,409 causally validated live SSE tool releases (median first-token delay 277.5\,ms, P95 563.3\,ms; complete-stream P50/P95 410.6/699.9\,ms).
Table~\ref{tab:main} and Figure~\ref{fig:endtoend} summarize the latency and data-movement trade-off for each policy.

\paragraph{Byte savings and latency versus fixed spreading.}
Relative to \textsc{Fixed spread}, \system cuts combined device writes and VPC snapshot traffic by 249~MiB (9.6\%, paired 95\% CI $[-303,-204]$~MiB) under recorded timing and 268~MiB (10.3\%, $[-310,-232]$~MiB) under live GPU timing—saving roughly 110~MiB in VPC payloads and 158~MiB in device writes live.
Rather than unconditionally migrating parents 80 times across all tasks, \system executes only 18 remote parent copies in each regime, selectively dispersing heavy GoogleTest builds while keeping lightweight Python and Git stages local.
P95 point estimates also favor \system by 0.89\,s recorded ($[-0.887,+0.371]$\,s) and 0.77\,s live ($[-0.766,+0.034]$\,s); although both P95 intervals span zero, \system completes faster on 27/40 recorded tasks (median $-30$\,ms) and 25/40 live tasks (median $-61$\,ms; Figure~\ref{fig:paired}).

\begin{table*}[t]
\centering
\caption{Live-GPU results by task family. Parent placements count each distinct retained parent and destination host once at the derivation barrier. Local placements reuse the source; remote placements correspond to verified peer copies. The P95 within each family equals its maximum.}
\label{tab:family-live}
\begin{tabular}{lr rr rr rr}
\toprule
& & \multicolumn{2}{c}{Within-family P95 (s)}
  & \multicolumn{2}{c}{Total (MiB)}
  & \multicolumn{2}{c}{Parent placements (local / remote)} \\
\cmidrule(lr){3-4}\cmidrule(lr){5-6}\cmidrule(lr){7-8}
Family & Tasks & \system & Fixed spread & \system & Fixed spread & \system & Fixed spread \\
\midrule
GoogleTest      & 10 & 14.96 & 15.00 & 1,478.66 & 1,644.21 & 11 / 9 & 20 / 20 \\
\texttt{mpmath} & 14 & 10.33 & 10.30 & 194.36 & 244.86 & 25 / 3 & 28 / 28 \\
NetworkX        & 12 & 3.17 & 3.19 & 612.38 & 654.74 & 21 / 3 & 24 / 24 \\
Git             & 4  & 2.83 & 2.74 & 60.44 & 70.36 & 5 / 3 & 8 / 8 \\
\bottomrule
\end{tabular}
\end{table*}

\paragraph{Where placement saves bytes.}
Table~\ref{tab:family-live} disaggregates the 40-task live cohort by workload family, counting each unique retained $(\text{parent}, \text{destination})$ pair once at the derivation barrier.
The largest byte reduction occurs in GoogleTest (165.55 of the 268.33~MiB total live savings), where \system selectively fans out 9 remote parent placements (out of 20 across the 10 tasks) to break build contention while keeping 11 lighter parents local.
On the three compact families (\texttt{mpmath}, NetworkX, and Git), where local co-location rarely saturates slots or memory, \system eliminates 51 of 60 remote parent copies: \texttt{mpmath} achieves the sharpest relative reduction (20.6\% fewer bytes while moving within-family P95 by only 34~ms), NetworkX saves 42.36~MiB, and Git saves 9.92~MiB (+85~ms on its four-task maximum).
Per-family parent placement counts remain identical under recorded timing, confirming that the byte reduction stems entirely from proactive barrier decisions while reactive migration stays dormant.

\paragraph{Eliminating the tail bottleneck of affinity placement.}
Compared with \sharedaffinity and \textsc{Ancestor-LRU}, \system cuts P95 latency by 43.5\% and 45.5\% under recorded timing and by 4.21\,s (38.5\%, $[-10.99,-0.61]$\,s) and 3.87\,s (36.5\%, $[-11.02,-0.54]$\,s) under live inference, in exchange for 7.6--9.5\% more bytes (+202 and +204~MiB live).
Under live inference, summed admission and restore wait is 91\,s for \sharedaffinity and 95\,s for \textsc{Ancestor-LRU}, compared with 22\,s for \system. Summed tool execution also rises from 276\,s for \system to 321\,s and 338\,s for the two affinity policies (Figure~\ref{fig:breakdown}).
\system avoids those multi-second stalls by selectively paying 58~MiB of VPC traffic (compared with 26~MiB for affinity policies and 168~MiB for fixed spreading).

\begin{figure}[t]
  \centering
  \includegraphics[width=\columnwidth]{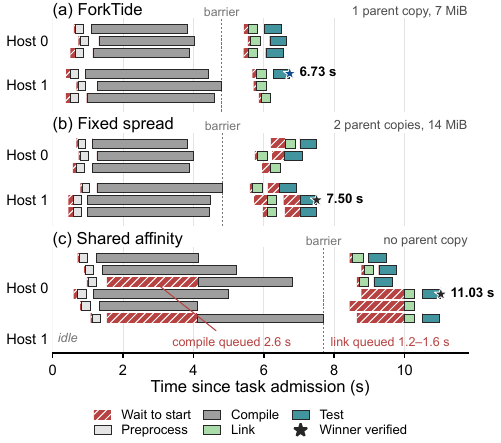}
  \Description{Three timelines of the same live-GPU GoogleTest task. Branch lanes on hosts 0 and 1 show wait-to-start intervals, preprocessing, compilation, linking, and tests. Dotted lines mark the parent-selection barrier and stars mark verified winner completion. ForkTide and Fixed spread use both hosts and finish in 6.73 and 7.50 seconds, with one and two parent copies, respectively. Shared affinity uses host 0, queues two compiles and three links, and finishes in 11.03 seconds.}
  \caption{Execution of the type-parameterized GoogleTest task at 72~MiB per host under live GPU timing. This task determines the 40-task P95 for \system and \textsc{Fixed spread}. Hatched spans show wait to tool start, dotted lines mark the parent-selection barrier, and stars mark verified winner completion.}
  \label{fig:timeline}
\end{figure}

\paragraph{Execution of the live P95 task.}
Figure~\ref{fig:timeline} traces the exact mechanism behind the 0.77\,s live P95 improvement on the type-parameterized GoogleTest task.
Under \sharedaffinity, placing all six siblings on host~0 saturates its four execution slots: two compiles stall for roughly 2.6\,s (pushing the parent-selection barrier to 7.70\,s) and three subsequent links queue for 1.2--1.6\,s.
Both \system and \textsc{Fixed spread} break that bottleneck with a 3+3 first-stage split that completes compilation by 4.80 and 4.83\,s, yet their barrier decisions diverge: whereas round-robin interleaving forces \textsc{Fixed spread} to transfer two parent checkpoints (14~MiB) and stalls the winner's link and test stages by 0.36 and 0.47\,s, \system keeps descendants co-located with their retained parent, cuts peer traffic in half (one 7~MiB copy), and reduces post-barrier queuing to 0.13 and 0.01\,s.

\paragraph{Tail structure and cohort sensitivity.}
Within the ten-task GoogleTest subset alone, live P95 reaches 14.96\,s for \system and 15.00\,s for \textsc{Fixed spread} versus 25.95\,s for \sharedaffinity and 25.98\,s for \textsc{Ancestor-LRU} (recorded P95: 14.01\,s vs.\ 13.64\,s).
Here, the heaviest value-parameterized unit reaches 57~MiB per branch (40~MiB ancestry plus 17~MiB private state), so even a balanced 3+3 host split permits only one resident sibling per 72~MiB host.
A full 40-task leave-one-out sensitivity check (Supplementary Section~C) shows that omitting this heavy unit leaves both pooled P95 point gains unchanged ($-0.887$\,s recorded, $-0.766$\,s live) and preserves strictly negative byte deltas ($-245.0$~MiB recorded, $[-291.8,-203.5]$; $-248.4$~MiB live, $[-288.4,-212.5]$).
Across all 40 single-task omissions, recorded P95 differences stay strictly negative in 40/40 subsets ($-0.887$ to $-0.047$\,s), whereas live P95 differences range from $-0.766$ to $+0.034$\,s (negative in 2/40 subsets)—demonstrating that data-movement savings hold robustly across workload mixes while single-task GPU timing variance governs near-tie live P95 comparisons.

\subsection{Design Ablations: Budget, Writes, and Broker}

\begin{figure}[t]
  \centering
  \includegraphics[width=\columnwidth]{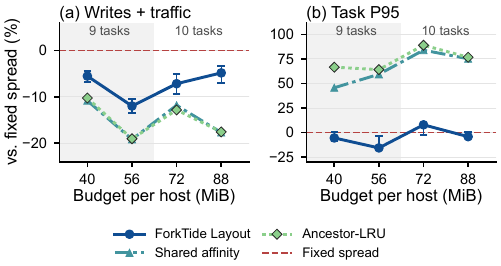}
  \Description{Two line charts against snapshot budgets of 40, 56, 72, and 88 MiB per host, expressed as percent change relative to fixed spread at the same budget. Panel a: writes plus traffic; ForkTide Layout is 4.8 to 12.0 percent lower with intervals below zero, and Shared affinity and Ancestor-LRU are 10 to 19 percent lower. Panel b: task P95; ForkTide Layout ranges from 16 percent lower at 56 MiB to 8 percent higher at 72 MiB, while Shared affinity and Ancestor-LRU are 45 to 89 percent higher. A shaded region marks the two smaller budgets, which use nine tasks; the larger budgets use ten.}
  \caption{GoogleTest budget sensitivity for \layoutpolicy and affinity-based controls, normalized to \textsc{Fixed spread} at each budget. Error bars show 95\% bootstrap CIs. Shaded budgets omit the 57~MiB task.}
  \label{fig:budget}
\end{figure}

\begin{table}[t]
\centering
\caption{Runtime write and invocation ablations on GoogleTest at 72~MiB per host (VPC path across 80 transfers in Table~S3; build writes across ten tasks in Table~S7).}
\label{tab:ablations}
\small
\setlength{\tabcolsep}{3pt}
\begin{tabular}{@{}lrrr@{}}
\toprule
Ablation & Baseline & Optimized & Delta \\
\midrule
GCC \texttt{-pipe} device writes (MiB) & 1,867.45 & 1,441.44 & $-22.8\%$ \\
GCC \texttt{-pipe} combined bytes (MiB) & 1,916.46 & 1,490.45 & $-22.2\%$ \\
Broker fixed copy overhead (ms) & 175.61 & 28.95 & $-83.5\%$ \\
\bottomrule
\end{tabular}
\end{table}

Three controlled ablations isolate the contribution of budget headroom and runtime optimizations (Figure~\ref{fig:budget} and Table~\ref{tab:ablations}; full matrices in Supplementary Sections~A and~C):
\begin{itemize}
  \item \textbf{Budget sensitivity (40--88~MiB).} Across all four snapshot budgets (under the pre-\texttt{-pipe} baseline, with zero demand migrations committed), \layoutpolicy cuts combined device writes and VPC traffic by 4.8--12.0\% relative to \textsc{Fixed spread} (every 95\% CI strictly below zero). At 56~MiB, where spreading also triggers contention, \layoutpolicy trims P95 latency by 1.01\,s (CI below zero); at 72~MiB without \texttt{-pipe} write suppression, single-node serialization of the 57~MiB task leaves P95 1.08\,s above \textsc{Fixed spread}.
  \item \textbf{Curbing transient compiler writes.} Enabling GCC \texttt{-pipe} pipes assembly straight to the assembler, eliminating transient intermediate files on OverlayFS and cutting device writes by 22.8\% (1,867.45 to 1,441.44~MiB) with identical VPC traffic; all main arms share this setting.
  \item \textbf{Persistent Unix-socket broker.} Replacing per-invocation container process launches with the persistent broker slashes the fitted fixed VPC transfer overhead by 6.1$\times$ (175.61\,ms to 28.95\,ms).
\end{itemize}

\subsection{Receiving-Lease Behavior Under Contention}
\label{sec:lease-results}

In our sequential single-task main queues, proactive placement balances concurrency upfront so reactive migration stays dormant: the demand router evaluates 42 cold candidates (recorded) and 246 candidates (live) with zero committed migrations, and its sole lease request is declined cleanly before any bytes move.
On the ten-task GoogleTest lease ablation, \textsc{Unleased} copies a 57~MiB snapshot before destination rechecking forces rejection, whereas \system declines a different stale candidate prior to transfer (saving 79.0~MiB paired across the run, CI $[-237.0,+0.02]$~MiB; P95 14.01\,s vs.\ 14.20\,s, $[-0.181,+0.009]$\,s).
Finally, in a targeted two-node race injecting a competing local request immediately after lease acquisition (Supplementary Figure~S1 and Table~S4), the lease holds the competitor pending while streaming 57~MiB over the VPC in 223~ms, committing the migrated build and passing two GoogleTest cases with verified artifact digests before the local request runs.

\paragraph{Overlapping task arrivals.}
To stress-test the lease protocol under sustained inter-task contention, we co-run two or four complete tasks simultaneously on two isolated local Docker workers sharing one NVMe SSD (each pinned to one Ryzen core plus its SMT sibling, four slots, 72~MiB tracked budget, 4~GiB cgroup ceiling, 64~MiB/s read cap, and an 8~ms / 2~Gbit/s bridge).
Each concurrency tier selects the longest held-out GoogleTest and \texttt{mpmath} traces prior to running either policy, shares identical binaries, plans, and per-task stage inputs across arms, and reverses execution order across two paired repeats.
All 24 winners pass output and artifact-digest checks while host pressure samples confirm concurrent tool execution from two to three tasks on a single worker.

Because overlapping arrivals continually erode peer headroom mid-flight, bilateral saturation leaves neither policy able to commit a migration, turning the workload into a sharp stress test of TOCTOU waste suppression (Table~\ref{tab:overlap}).
Under identical parent placements, \textsc{Unleased} repeatedly triggers speculative cold copies whose admissions fail post-transfer—wasting two 57~MiB copies (114.00~MiB) at two-task overlap and nine copies (76.00~MiB) at four-task overlap—whereas \system's receiving lease intercepts 1 and 15 stale candidates prior to network transmission, eliminating 100\% of abandoned wire bytes and reducing total combined bytes by 42.6\% and 16.1\%.
Because no cross-host migrations commit in either arm while both workers contend on one physical NVMe SSD, batch makespan across the two matched repeats tracks local storage writeback and scheduler jitter: \system edges out \textsc{Unleased} in two-task median (29.40 vs.\ 30.14\,s) while finishing higher in paired per-task median ($+1.21$ and $+6.05$\,s) and batch maximum (32.74 vs.\ 32.22\,s; 44.78 vs.\ 41.66\,s).
These runs thus verify the lease's core design property under sustained multi-task pressure—zero futile wire copies when destination capacity saturates mid-decision—complementing the two-node race that exercises a committed remote offload.

\begin{table*}[t]
\centering
\caption{Real overlapping tasks on two local workers, two matched repeats per row. Wire bytes count peer checkpoint request bodies once. Abandoned copies are a subset of total wire bytes. Combined bytes add workers' device writes to total wire bytes. Both policies commit zero demand migrations.}
\label{tab:overlap}
\begin{tabular}{rlrrrrrr}
\toprule
& & & \multicolumn{2}{c}{Winner time (s)} & \multicolumn{2}{c}{Peer traffic (MiB)} & Combined \\
\cmidrule(lr){4-5}\cmidrule(lr){6-7}
Tasks/batch & Policy & Winners & Median & Maximum & Total & Abandoned & (MiB) \\
\midrule
2 & Unleased & 4 & 30.14 & 32.22 & 130.00 & 114.00 & 365.69 \\
2 & \system  & 4 & 29.40 & 32.74 &  16.00 &   0.00 & 210.06 \\
4 & Unleased & 8 & 35.25 & 41.66 & 106.01 &  76.00 & 472.28 \\
4 & \system  & 8 & 40.76 & 44.78 &  30.00 &   0.00 & 396.07 \\
\bottomrule
\end{tabular}
\end{table*}

\subsection{Control-Plane and Planning Overhead}
\label{sec:overhead}

To quantify coordination overhead, we measure 1,920 closed-loop scene lifecycles (register, zero-ETA forecast, native broker \texttt{fork}, cancel, and cleanup of an 8~MiB ancestor plus 4~MiB private branch) across 1--32 concurrent clients on a 12-core AMD Ryzen~9~7845HX (one Docker worker, four slots, 256~MiB budget, three fresh Go/broker pairs per concurrency).
At a single client, HTTP registration, forecast, and cancel acks complete in 0.185/0.294, 0.173/0.273, and 0.172/0.302~ms (P50/P99), while polled wall-clock latency to broker \texttt{fork} readiness and full cleanup is 22.11/30.82~ms and 7.48/10.30~ms, respectively.
Across loads, the Go controller peaks at 15.09~MiB RSS, spends 15.4--18.5~$\mu$s per scheduler dispatch, and consumes 10.1--41.8\% of one CPU core. It sustains 37.5 full lifecycles/s at four clients (74.9 broker transitions/s over Unix socket) and 14.0k~HTTP requests/s at 32 clients (predominantly polls).

\begin{figure}[t]
  \centering
  \includegraphics[width=\columnwidth]{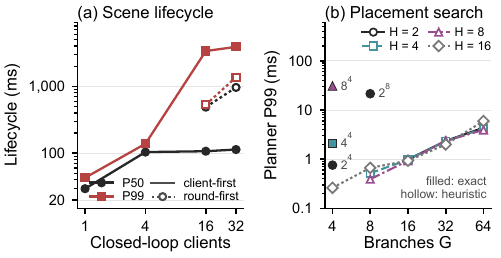}
  \Description{Two logarithmic latency plots. Panel a shows lifecycle median and P99 at one, four, sixteen, and thirty-two clients with client-first scene IDs, with additional round-first measurements at sixteen and thirty-two. Round-first ordering raises the median and lowers P99 at both measured loads. Panel b plots planner P99 by branch count for two, four, eight, and sixteen modeled hosts. Filled points mark exact assignment searches and hollow connected points mark the three-candidate heuristic.}
  \caption{Local controller and planner overhead. (a)~Scene lifecycle P50 and P99 under client-first and round-first scene IDs. (b)~Planner P99 for $G$ branches and $H$ modeled hosts. Filled points show exact search with $H^G$ assignments, and hollow points show the heuristic.}
  \label{fig:overhead}
\end{figure}

Figure~\ref{fig:overhead}a exposes how queue tie-breaking governs saturation tails independently of per-dispatch cost.
When continuous equal-priority, zero-ETA forecasts saturate the four-slot queue at 16--32 clients, sorting ties lexicographically by client-first scene ID permits earlier client prefixes to overtake waiting requests repeatedly, driving P99 to 3.38--3.90\,s while median latency stays near 110\,ms.
Ordering IDs round-first restores iteration fairness across clients and cuts P99 by 2.8--6.4$\times$ (to 0.53 and 1.37\,s, at the expected cost of higher queueing medians), pinpointing admission tie-breaking rather than Go dispatch overhead as the lever controlling tail fairness under saturation.

Across 3,000 single-core calls to the placement planner (Figure~\ref{fig:overhead}b), exhaustive enumeration peaks at 30.91~ms P99 precisely at the 4,096-assignment cutoff ($G=4, H=8$), while the three-candidate heuristic above that boundary holds P99 under 2.4~ms at $G=32$ and at most 5.96~ms at $G=64$ across all tested host counts (full grids in Supplementary Tables~S10 and~S11).

\subsection{Sensitivity to Multi-Second Model Decoding}
\label{sec:long-inference}

Finally, we probe the regime boundary where LLM generation slows from sub-second token streams to multi-second reasoning.
We pair \system and \textsc{Fixed spread} across four pre-selected tasks (one per family) on two local Docker workers (72~MiB budget each) served by quantized \texttt{Qwen2.5-Coder-3B-Instruct} (Q4\_K\_M)~\cite{qwencoder} over two GPU continuous-batching slots, modifying both the model scale and a structured justification prompt that enforces longer outputs before verified tool release.
All eight winners verify cleanly alongside 175 causally checked SSE streams whose engine decode ranges from 2.00 to 3.47~s (P50/P95 2.44/3.07~s); six-branch contention over the two GPU slots expands client SSE elapsed latency to 7.50/9.05~s (P50/P95; first-token median 5.09~s).

\begin{table}[t]
\centering
\caption{Four matched tasks with longer live decoding. Total comprises device writes and peer snapshot traffic across the four tasks.}
\label{tab:long-inference}
\begin{tabular}{lrrr}
\toprule
& \multicolumn{2}{c}{Winner time (s)} & Total \\
\cmidrule(lr){2-3}
Policy & Median & Maximum & (MiB) \\
\midrule
Fixed spread & 32.65 & 40.37 & 140.46 \\
\system      & 33.90 & 43.43 & 116.15 \\
\bottomrule
\end{tabular}
\end{table}

Under this decode-bound regime, \system retains and even amplifies its data-movement savings—cutting combined bytes by 17.3\% (116.15 vs.\ 140.46~MiB, Table~\ref{tab:long-inference}) and eliminating peer transfers completely across Python and Git (7.00 vs.\ 20.00~MiB peer traffic overall; Supplementary Table~S12)—while trailing on task median (+1.25\,s) and maximum (+3.06\,s, slower on 3/4 tasks).
This latency reversal cleanly delineates the operating boundary captured by Equation~\eqref{eq:obj}: once multi-second generation on two shared GPU slots stretches per-turn latencies to 7.5--9.0\,s, LLM queueing dominates end-to-end execution and naturally staggers sibling tool arrivals across seconds, diminishing synchronized host contention while leaving \system's bandwidth and write-avoidance gains intact.

\section{Related Work}
\label{sec:related}

\paragraph{Agent state and workspace forks.}
DeltaBox integrates filesystem layering with warm-template process restoration for millisecond-scale rollback~\cite{deltabox}.
TimeTravelContainer uses CoW workspace forks for live tool sessions~\cite{ttc}, and BunshinRL introduces workspace forks, tool-prefix caching, and speculative execution for agentic RL~\cite{bunshin}.
While these systems establish how branches reuse parent state, \system addresses how to schedule and place lineages across hosts when shared memory preservation interacts with concurrent tool saturation—accounting for one-time parent materialization alongside multi-stage slot contention.
Our \textsc{Ancestor-LRU} control evaluates ancestry-aware eviction on our shared runtime rather than reproducing BunshinRL's full end-to-end stack.

\paragraph{Sandbox multiplexing and cold starts.}
TideSand schedules tool calls, swaps memory ahead of requests, and selectively rolls back sandboxes to preserve latency~\cite{tidesand}.
AgentZip compresses memory across related workspaces and aligns compression with execution~\cite{agentzip}, while Sandman orchestrates production RL sandbox pools at scale~\cite{sandman}.
In serverless computing, Catalyzer~\cite{catalyzer} and FaasCache~\cite{faascache} optimize initialization-less restore and greedy-dual keep-alive for independent functions.
Branching code agents add two structural dimensions to caching and multiplexing: shared resident lineage memory (Eq.~\ref{eq:resident}) and the cross-host parent-copy trade-off against correlated tool queues (Eq.~\ref{eq:obj}).
Even as faster snapshot engines emerge, clusters face this placement tension whenever sibling bursts contend for compute or storage lanes.

\section{Scope and Reproducibility}
\label{sec:scope}

\paragraph{Model and search boundaries.}
Our primary live study runs Qwen2.5-0.5B-Instruct and our decoding sensitivity check uses longer Qwen2.5-Coder-3B-Instruct outputs on four tasks; other models and prompt lengths can shift sibling arrival overlap and transfer break-even points.
To isolate scheduling cleanly from LLM search stochasticity, both evaluations fix branch topologies, actions, and winners; end-to-end repair accuracy under delay-induced branch divergence (e.g., on SWE-bench~\cite{swebench}) warrants dedicated study.

\paragraph{Cluster scale and external baselines.}
Our experiments pair two cloud VMs at 72~MiB with a four-budget \layoutpolicy sweep, leave-one-out checks, workstation overlap and 3B decode studies, and planner scaling up to 16 modeled hosts; larger physical clusters, repeated cloud runs, multi-budget live sweeps, and prolonged asymmetric arrival skew remain open.
Because our cloud guests lack nested KVM for DeltaBox~v3~\cite{deltabox-artifact} and the Linux~6.16+, patched CRIU~4.1, and restricted traces for TideBox~\cite{tidebox-artifact}, all evaluations benchmark matched internal policies atop a shared runtime.

\paragraph{Artifact availability.}
Task definitions, disjoint calibration sets, verified container/source digests, traces, and stratified bootstrap scripts reside in the repository, with full parameterizations and causal checks in Supplementary Sections~C and~D.

\section{Conclusion}
\label{sec:conclusion}

Branching code agents need to share ancestor state while distributing concurrent builds and restores.
\system preserves physical sharing after eviction through incremental restore at tool boundaries. Its planner prices contention across tool stages, and receiving leases reserve target capacity for reactive migration.

Across 40 GoogleTest, Python, and Git tasks on two cloud VMs under recorded and live GPU timing, \system cuts device writes and VPC traffic by 9.6--10.3\% relative to fixed spreading, with lower P95 point estimates. Relative to affinity baselines, it reduces P95 latency by 36.5--45.5\%.

\bibliographystyle{ACM-Reference-Format}
\bibliography{references}


\begin{thebibliography}{15}


\ifx \showCODEN    \undefined \def \showCODEN     #1{\unskip}     \fi
\ifx \showISBNx    \undefined \def \showISBNx     #1{\unskip}     \fi
\ifx \showISBNxiii \undefined \def \showISBNxiii  #1{\unskip}     \fi
\ifx \showISSN     \undefined \def \showISSN      #1{\unskip}     \fi
\ifx \showLCCN     \undefined \def \showLCCN      #1{\unskip}     \fi
\ifx \shownote     \undefined \def \shownote      #1{#1}          \fi
\ifx \showarticletitle \undefined \def \showarticletitle #1{#1}   \fi
\ifx \showURL      \undefined \def \showURL       {\relax}        \fi
\providecommand\bibfield[2]{#2}
\providecommand\bibinfo[2]{#2}
\providecommand\natexlab[1]{#1}
\providecommand\showeprint[2][]{arXiv:#2}
\makeatletter
\@ifundefined{NAT@parse@date}{}{\let\NAT@parse@date@orig\NAT@parse@date}
\@ifundefined{NAT@parse@date}{}{\def\NAT@parse@date#1#2#3#4#5#6@@{\NAT@parse@date@orig#1#2#3#4#5#6@@\def\NAT@tempyear{0000}\def\NAT@tempexlab{{?}}\ifx\NAT@year\NAT@tempyear\ifx\NAT@exlab\NAT@tempexlab\def\NAT@date{[n.\,d.]}\else\edef\NAT@date{[n.\,d.]\NAT@exlab}\fi\fi}}
\makeatother

\bibitem[{DeltaBox Artifact Authors}(2026)]%
        {deltabox-artifact}
\bibfield{author}{\bibinfo{person}{{DeltaBox Artifact Authors}}.}
  \bibinfo{year}{2026}\natexlab{}.
\newblock \bibinfo{title}{{DeltaBox} {ATC} 2026 Artifact, version 3}.
\newblock \bibinfo{howpublished}{Zenodo record 24136571}.
\newblock
\urldef\tempurl%
\url{https://zenodo.org/records/24136571}
\showURL{%
\tempurl}


\bibitem[Dong et~al\mbox{.}(2026)]%
        {deltabox}
\bibfield{author}{\bibinfo{person}{Yunpeng Dong}, \bibinfo{person}{Jingkai He},
  \bibinfo{person}{Shiqi Liu}, \bibinfo{person}{Yuze Hou},
  \bibinfo{person}{Dong Du}, \bibinfo{person}{Zhonghu Xu}, \bibinfo{person}{Si
  Yu}, \bibinfo{person}{Baochuan Yang}, \bibinfo{person}{Yubin Xia}, {and}
  \bibinfo{person}{Haibo Chen}.} \bibinfo{year}{2026}\natexlab{}.
\newblock \showarticletitle{{DeltaBox}: Millisecond-Scale Sandbox Checkpoint
  and Rollback for Stateful {AI} Agents}. In \bibinfo{booktitle}{\emph{ACM
  SIGOPS Annual Technical Conference (ATC)}}. \bibinfo{publisher}{ACM},
  \bibinfo{address}{New York, NY, USA}, \bibinfo{numpages}{16}~pages.
\newblock
\href{https://doi.org/10.1145/3828523.3857015}{doi:\nolinkurl{10.1145/3828523.3857015}}


\bibitem[Du et~al\mbox{.}(2020)]%
        {catalyzer}
\bibfield{author}{\bibinfo{person}{Dong Du}, \bibinfo{person}{Tianyi Yu},
  \bibinfo{person}{Yubin Xia}, \bibinfo{person}{Binyu Zang},
  \bibinfo{person}{Guanglu Yan}, \bibinfo{person}{Chenggang Qin},
  \bibinfo{person}{Qixuan Wu}, {and} \bibinfo{person}{Haibo Chen}.}
  \bibinfo{year}{2020}\natexlab{}.
\newblock \showarticletitle{{Catalyzer}: Sub-millisecond Startup for Serverless
  Computing with Initialization-less Booting}. In
  \bibinfo{booktitle}{\emph{International Conference on Architectural Support
  for Programming Languages and Operating Systems (ASPLOS)}}.
  \bibinfo{publisher}{ACM}, \bibinfo{address}{New York, NY, USA},
  \bibinfo{pages}{467--481}.
\newblock
\href{https://doi.org/10.1145/3373376.3378512}{doi:\nolinkurl{10.1145/3373376.3378512}}


\bibitem[Fuerst and Sharma(2021)]%
        {faascache}
\bibfield{author}{\bibinfo{person}{Alexander Fuerst} {and}
  \bibinfo{person}{Prateek Sharma}.} \bibinfo{year}{2021}\natexlab{}.
\newblock \showarticletitle{{FaasCache}: Keeping Serverless Computing Alive
  with Greedy-Dual Caching}. In \bibinfo{booktitle}{\emph{International
  Conference on Architectural Support for Programming Languages and Operating
  Systems (ASPLOS)}}. \bibinfo{publisher}{ACM}, \bibinfo{address}{New York, NY,
  USA}, \bibinfo{pages}{386--400}.
\newblock
\href{https://doi.org/10.1145/3445814.3446757}{doi:\nolinkurl{10.1145/3445814.3446757}}


\bibitem[Guo et~al\mbox{.}(2026)]%
        {ttc}
\bibfield{author}{\bibinfo{person}{Zizheng Guo}, \bibinfo{person}{Yanqing
  Zhang}, \bibinfo{person}{Nathaniel Pinckney}, \bibinfo{person}{Cunxi Yu},
  {and} \bibinfo{person}{Brucek Khailany}.} \bibinfo{year}{2026}\natexlab{}.
\newblock \bibinfo{title}{{TimeTravelContainer}: A Live Forking Sandbox for
  Stateful Agent Exploration}.
\newblock \bibinfo{howpublished}{arXiv:2611.32255}.
\newblock
\urldef\tempurl%
\url{https://arxiv.org/abs/2611.32255}
\showURL{%
\tempurl}


\bibitem[Huang et~al\mbox{.}(2026)]%
        {bunshin}
\bibfield{author}{\bibinfo{person}{Yutong Huang}, \bibinfo{person}{Vikranth
  Srivatsa}, \bibinfo{person}{Alex Asch}, {and} \bibinfo{person}{Yiying
  Zhang}.} \bibinfo{year}{2026}\natexlab{}.
\newblock \bibinfo{title}{{BunshinRL}: Whole-Workspace Forking for Agentic
  Reinforcement Learning Rollouts}.
\newblock \bibinfo{howpublished}{arXiv:2611.10453v2}.
\newblock
\urldef\tempurl%
\url{https://arxiv.org/abs/2611.10453v2}
\showURL{%
\tempurl}


\bibitem[Jimenez et~al\mbox{.}(2024)]%
        {swebench}
\bibfield{author}{\bibinfo{person}{Carlos~E. Jimenez}, \bibinfo{person}{John
  Yang}, \bibinfo{person}{Alexander Wettig}, \bibinfo{person}{Shunyu Yao},
  \bibinfo{person}{Kexin Pei}, \bibinfo{person}{Ofir Press}, {and}
  \bibinfo{person}{Karthik Narasimhan}.} \bibinfo{year}{2024}\natexlab{}.
\newblock \bibinfo{title}{{SWE-bench}: Can Language Models Resolve Real-World
  {GitHub} Issues?}
\newblock \bibinfo{howpublished}{International Conference on Learning
  Representations (ICLR)}.
\newblock
\urldef\tempurl%
\url{https://arxiv.org/abs/2310.06770}
\showURL{%
\tempurl}


\bibitem[Li et~al\mbox{.}(2026b)]%
        {agentzip}
\bibfield{author}{\bibinfo{person}{Mengming Li}, \bibinfo{person}{Ceyu Xu},
  \bibinfo{person}{Qijun Zhang}, \bibinfo{person}{Jiangnan Yu},
  \bibinfo{person}{Xiangfeng Sun}, \bibinfo{person}{Haohui Mai}, {and}
  \bibinfo{person}{Zhiyao Xie}.} \bibinfo{year}{2026}\natexlab{b}.
\newblock \bibinfo{title}{Memory Compression for High-Fanout Agent Sandboxes}.
\newblock \bibinfo{howpublished}{arXiv:2609.11294}.
\newblock
\urldef\tempurl%
\url{https://arxiv.org/abs/2609.11294}
\showURL{%
\tempurl}


\bibitem[Li et~al\mbox{.}(2026a)]%
        {tidesand}
\bibfield{author}{\bibinfo{person}{Shulu Li}, \bibinfo{person}{Hanchen Li},
  \bibinfo{person}{Xiaokun Chen}, \bibinfo{person}{Qiuyang Mang},
  \bibinfo{person}{Hanfei Chen}, \bibinfo{person}{Jacky Kwok},
  \bibinfo{person}{Hanfei Yu}, \bibinfo{person}{Alvin Cheung},
  \bibinfo{person}{Edward~A. Lee}, \bibinfo{person}{Joseph~E. Gonzalez}, {and}
  \bibinfo{person}{Ion Stoica}.} \bibinfo{year}{2026}\natexlab{a}.
\newblock \bibinfo{title}{{TideSand}: Performance-Accurate Sandbox Multiplexing
  for {LLM} Agents}.
\newblock \bibinfo{howpublished}{arXiv:2611.31118}.
\newblock
\urldef\tempurl%
\url{https://arxiv.org/abs/2611.31118}
\showURL{%
\tempurl}


\bibitem[{Linux Kernel Developers}(nda)]%
        {linux-pagemap}
\bibfield{author}{\bibinfo{person}{{Linux Kernel Developers}}.}
  \bibinfo{year}{n.d.}\natexlab{a}.
\newblock \bibinfo{title}{Examining Process Page Tables}.
\newblock \bibinfo{howpublished}{Linux kernel documentation}.
\newblock
\urldef\tempurl%
\url{https://docs.kernel.org/admin-guide/mm/pagemap.html}
\showURL{%
\tempurl}


\bibitem[{Linux Kernel Developers}(ndb)]%
        {linux-overlayfs}
\bibfield{author}{\bibinfo{person}{{Linux Kernel Developers}}.}
  \bibinfo{year}{n.d.}\natexlab{b}.
\newblock \bibinfo{title}{Overlay Filesystem}.
\newblock \bibinfo{howpublished}{Linux kernel documentation}.
\newblock
\urldef\tempurl%
\url{https://docs.kernel.org/filesystems/overlayfs.html}
\showURL{%
\tempurl}


\bibitem[{Qwen Team}(2024)]%
        {qwencoder}
\bibfield{author}{\bibinfo{person}{{Qwen Team}}.}
  \bibinfo{year}{2024}\natexlab{}.
\newblock \bibinfo{title}{{Qwen2.5-Coder} Technical Report}.
\newblock \bibinfo{howpublished}{arXiv:2409.12186}.
\newblock
\urldef\tempurl%
\url{https://arxiv.org/abs/2409.12186}
\showURL{%
\tempurl}


\bibitem[{TideSand Authors}(2026)]%
        {tidebox-artifact}
\bibfield{author}{\bibinfo{person}{{TideSand Authors}}.}
  \bibinfo{year}{2026}\natexlab{}.
\newblock \bibinfo{title}{{TideBox}: Trace Replay and Evaluation Harness}.
\newblock \bibinfo{howpublished}{Software artifact}.
\newblock
\urldef\tempurl%
\url{https://github.com/TideSand/tidebox}
\showURL{%
\tempurl}


\bibitem[Yan et~al\mbox{.}(2026)]%
        {sandman}
\bibfield{author}{\bibinfo{person}{Yiming Yan}, \bibinfo{person}{Hongyang
  Wang}, \bibinfo{person}{Wenbo Chen}, \bibinfo{person}{Xuan Wang},
  \bibinfo{person}{Yichuan Li}, \bibinfo{person}{Jingguo Liu},
  \bibinfo{person}{Xian Li}, \bibinfo{person}{Leo Fan}, \bibinfo{person}{Chen
  Qi}, \bibinfo{person}{Siwei Li}, \bibinfo{person}{Qianli Wu},
  \bibinfo{person}{Ruochen Wen}, \bibinfo{person}{Qian Qu},
  \bibinfo{person}{Zheshen Wang}, {and} \bibinfo{person}{Benoit Dumoulin}.}
  \bibinfo{year}{2026}\natexlab{}.
\newblock \bibinfo{title}{{Sandman}: A Sandbox Service for Production Agentic
  Reinforcement Learning}.
\newblock \bibinfo{howpublished}{arXiv:2610.39711v2}.
\newblock
\urldef\tempurl%
\url{https://arxiv.org/abs/2610.39711v2}
\showURL{%
\tempurl}


\bibitem[Yang et~al\mbox{.}(2024)]%
        {qwen}
\bibfield{author}{\bibinfo{person}{An Yang}, \bibinfo{person}{Baosong Yang},
  \bibinfo{person}{Beichen Zhang}, \bibinfo{person}{Binyuan Hui},
  \bibinfo{person}{Bo Zheng}, {et~al\mbox{.}}} \bibinfo{year}{2024}\natexlab{}.
\newblock \bibinfo{title}{{Qwen2.5} Technical Report}.
\newblock \bibinfo{howpublished}{arXiv:2412.15115}.
\newblock
\urldef\tempurl%
\url{https://arxiv.org/abs/2412.15115}
\showURL{%
\tempurl}


\end{thebibliography}
\clearpage
\twocolumn[\section*{Supplementary Material}]
\newcommand{\CompileWidthRows}{%
Preprocess & 1.000 & 1.015 & 1.017 & 1.023 & 1.035 \\
Compile & 1.000 & 1.318 & 1.319 & 1.327 & 1.339 \\
Link & 1.000 & 1.013 & 1.042 & 1.058 & 1.094 \\
Test & 1.000 & 1.027 & 1.234 & 1.328 & 1.680 \\
}

\newcommand{\LinkRows}{%
4 & 183.57 & 191.49 & 40.27 & 46.97 \\
12 & 213.93 & 221.67 & 72.46 & 80.67 \\
20 & 242.25 & 251.88 & 104.73 & 111.88 \\
63 & 388.35 & 398.93 & 274.34 & 277.66 \\
}

\newcommand{\BudgetRows}{%
40 & 9 & 2.65 / 6.21 / 1,418 & 2.85 / 6.57 / 1,500 & 4.70 / 9.57 / 1,338 & 5.09 / 10.95 / 1,347 \\
56 & 9 & 2.11 / 5.38 / 1,317 & 2.47 / 6.39 / 1,496 & 3.76 / 10.18 / 1,210 & 3.73 / 10.49 / 1,211 \\
72 & 10 & 2.36 / 14.99 / 1,916 & 2.48 / 13.91 / 2,064 & 4.10 / 25.58 / 1,820 & 3.99 / 26.28 / 1,800 \\
88 & 10 & 2.36 / 12.80 / 1,893 & 2.45 / 13.37 / 1,989 & 3.65 / 23.42 / 1,638 & 3.70 / 23.62 / 1,640 \\
}

\newcommand{\BudgetPairedRows}{%
40 & $-0.367\;[-0.587,\,+0.004]$ & $-82.9\;[-103.5,\,-65.4]$ \\
56 & $-1.009\;[-1.009,\,-0.227]$ & $-179.1\;[-203.0,\,-156.0]$ \\
72 & $+1.083\;[-0.360,\,+1.083]$ & $-147.9\;[-192.3,\,-104.6]$ \\
88 & $-0.575\;[-0.575,\,+0.011]$ & $-96.2\;[-139.7,\,-68.4]$ \\
}

\newcommand{\MainPairedRows}{%
\multicolumn{3}{@{}l}{\textit{Recorded timing}} \\
Fixed spread & $-0.887\;[-0.887,\,+0.371]$ & $-249.2\;[-302.7,\,-204.2]$ \\
SA & $-4.065\;[-12.175,\,-0.549]$ & $+200.2\;[+115.8,\,+287.7]$ \\
AL & $-4.404\;[-11.222,\,-0.869]$ & $+165.6\;[+110.2,\,+204.5]$ \\
\multicolumn{3}{@{}l}{\textit{Live GPU timing}} \\
Fixed spread & $-0.766\;[-0.766,\,+0.034]$ & $-268.3\;[-310.0,\,-232.3]$ \\
SA & $-4.208\;[-10.987,\,-0.609]$ & $+202.3\;[+143.9,\,+249.8]$ \\
AL & $-3.869\;[-11.023,\,-0.544]$ & $+203.8\;[+141.8,\,+252.3]$ \\
}

\newcommand{\TaskRows}{%
\midrule
\multicolumn{9}{l}{\textit{GoogleTest}} \\
sample-leak-listener & 1.889 & 1.913 & 3.214 & 3.188 & 2.981 & 3.382 & 3.828 & 3.675 \\
listener-events & 2.052 & 2.044 & 3.440 & 3.441 & 3.356 & 3.272 & 4.088 & 4.169 \\
value-parameterized & 14.015 & 13.643 & 26.190 & 25.237 & 14.959 & 14.995 & 25.946 & 25.982 \\
type-parameterized & 5.273 & 6.160 & 9.483 & 9.677 & 6.735 & 7.501 & 11.028 & 10.604 \\
unittest-api & 2.591 & 2.581 & 3.657 & 4.416 & 3.942 & 3.622 & 5.031 & 5.147 \\
standalone-main & 1.895 & 2.051 & 2.952 & 3.103 & 3.070 & 3.187 & 3.761 & 3.913 \\
death-test & 4.549 & 5.132 & 8.155 & 8.297 & 6.072 & 6.147 & 8.388 & 8.188 \\
sole-header & 2.011 & 1.973 & 3.140 & 3.196 & 3.275 & 2.997 & 3.806 & 4.164 \\
list-tests & 3.004 & 3.059 & 5.006 & 5.162 & 4.039 & 4.316 & 6.043 & 5.714 \\
shuffle-tests & 1.996 & 2.254 & 3.648 & 3.418 & 3.498 & 3.110 & 4.265 & 4.004 \\
\midrule
\multicolumn{9}{l}{\textit{mpmath}} \\
basic\_ops & 1.331 & 1.249 & 2.237 & 1.416 & 2.980 & 2.870 & 3.805 & 3.132 \\
elliptic & 8.789 & 8.836 & 9.338 & 17.641 & 10.334 & 10.300 & 10.943 & 18.816 \\
fp & 1.911 & 1.953 & 2.179 & 3.787 & 3.917 & 3.972 & 5.099 & 3.990 \\
gammazeta & 2.215 & 2.285 & 4.097 & 4.104 & 3.729 & 3.696 & 5.744 & 4.098 \\
interval & 1.290 & 1.340 & 1.437 & 1.474 & 3.155 & 2.992 & 2.976 & 3.223 \\
linalg & 1.304 & 1.275 & 1.344 & 1.359 & 2.644 & 3.032 & 2.745 & 2.821 \\
matrices & 1.476 & 1.507 & 2.528 & 2.535 & 3.169 & 3.229 & 3.022 & 3.211 \\
quad & 3.547 & 3.522 & 3.837 & 3.844 & 4.928 & 5.100 & 5.542 & 5.472 \\
bitwise & 1.170 & 1.257 & 1.255 & 1.294 & 2.731 & 2.818 & 2.859 & 2.849 \\
compatibility & 1.436 & 1.519 & 1.583 & 1.559 & 2.804 & 3.159 & 2.852 & 2.843 \\
convert & 2.275 & 2.333 & 4.324 & 4.327 & 3.957 & 3.783 & 4.249 & 4.106 \\
diff & 1.219 & 1.275 & 1.293 & 2.026 & 2.976 & 2.772 & 2.795 & 2.964 \\
str & 1.109 & 1.151 & 1.828 & 1.196 & 2.285 & 2.570 & 2.259 & 3.006 \\
trig & 1.021 & 1.050 & 1.156 & 1.817 & 2.468 & 2.987 & 2.842 & 3.455 \\
\midrule
\multicolumn{9}{l}{\textit{NetworkX}} \\
bridges & 1.259 & 1.270 & 2.231 & 1.479 & 2.787 & 2.771 & 3.663 & 2.869 \\
chordal & 1.377 & 1.481 & 1.512 & 2.423 & 3.166 & 3.190 & 3.115 & 3.240 \\
clique & 1.460 & 1.439 & 1.579 & 1.601 & 3.045 & 3.121 & 3.180 & 3.165 \\
cluster & 1.409 & 1.440 & 1.516 & 1.584 & 2.720 & 3.030 & 2.714 & 2.955 \\
core & 1.177 & 1.167 & 1.933 & 1.304 & 2.705 & 2.767 & 3.334 & 3.336 \\
dag & 1.559 & 1.626 & 2.777 & 1.735 & 2.960 & 3.063 & 3.013 & 4.085 \\
efficiency & 1.020 & 1.057 & 1.810 & 1.815 & 2.643 & 2.510 & 3.369 & 3.364 \\
euler & 1.424 & 1.451 & 2.500 & 1.592 & 3.060 & 2.962 & 3.796 & 2.979 \\
graphical & 1.527 & 1.528 & 2.743 & 2.697 & 2.788 & 3.074 & 3.251 & 2.995 \\
matching & 1.349 & 1.401 & 1.495 & 1.555 & 2.707 & 2.854 & 4.033 & 3.079 \\
reciprocity & 1.365 & 1.381 & 1.464 & 1.512 & 2.895 & 2.985 & 2.916 & 2.901 \\
triads & 1.642 & 1.582 & 1.641 & 1.657 & 2.789 & 2.961 & 3.080 & 3.849 \\
\midrule
\multicolumn{9}{l}{\textit{Git}} \\
add-guide & 0.677 & 0.665 & 0.849 & 0.883 & 2.742 & 2.645 & 2.545 & 3.018 \\
edit-example & 0.757 & 0.793 & 1.017 & 0.943 & 2.539 & 2.707 & 2.667 & 2.653 \\
rename-guide & 0.812 & 0.803 & 1.016 & 0.886 & 2.826 & 2.550 & 2.608 & 2.712 \\
delete-sample & 0.661 & 0.660 & 0.770 & 0.867 & 2.700 & 2.741 & 2.396 & 2.730 \\
}

\appendix
\setlength{\textfloatsep}{12pt plus 2pt minus 2pt}
\setlength{\dbltextfloatsep}{12pt plus 2pt minus 2pt}
\setlength{\floatsep}{10pt plus 2pt minus 2pt}
\setlength{\dblfloatsep}{10pt plus 2pt minus 2pt}

\setcounter{table}{0}
\setcounter{figure}{0}
\renewcommand{\theHtable}{supp.\arabic{table}}
\renewcommand{\theHfigure}{supp.\arabic{figure}}
\renewcommand{\thetable}{S\arabic{table}}
\renewcommand{\thefigure}{S\arabic{figure}}

\section{Physical and Service Calibration}
\label{sup:calibration}

\paragraph{Tracked state and local restore.}
Our native sharing microbenchmarks use an 11~MiB root mapping, two 1~MiB intermediate layers, and 2--4~MiB private regions, sweeping restore width over $\{1, 2, 4, 8\}$ and rebuilt ancestry over $\{0, 1, 2, 11, 12, 13\}$~MiB.
Before each wave, the harness verifies page-cache residency of image files and records ancestry reconstruction, private-state loading, and tool execution separately.
After verifying tool output and private-region digests, distinct physical frame counts are extracted from Linux \texttt{pagemap}~\cite{linux-pagemap}.
A companion write probe mutates an inherited page inside an OverlayFS workspace~\cite{linux-overlayfs} to verify copy-on-write isolation.

Table~\ref{tab:supp-restore} extends the main-text restore table to all six ancestor reconstruction sizes for 4~MiB private regions.
Here, \emph{0~MiB rebuilt ancestry} indicates that the shared ancestor mapping is already resident in memory, whereas \emph{warm/cold cache} refers to the OS page cache for backing image files.
Across eight co-located siblings each mapping 12~MiB of shared ancestry and 4~MiB of private state (128~MiB total virtual memory), physical frames total 44~MiB; across a separate four-child probe spanning two lineages, 48~MiB of ancestor mappings resolve to 13~MiB of shared physical pages alongside 8~MiB of distinct private pages.

\begin{table}[t]
\centering
\caption{Local batch readiness in milliseconds at 4~MiB of private state per branch (medians across eight repeats).}
\label{tab:supp-restore}
\begin{tabular}{llrrrr}
\toprule
Cache & Rebuilt & \multicolumn{4}{c}{Restore width} \\
\cmidrule(lr){3-6}
& ancestry & 1 & 2 & 4 & 8 \\
\midrule
Warm & 0 MiB  & 3.27 & 5.53 & 6.10 & 8.26 \\
Warm & 1 MiB  & 5.37 & 6.21 & 7.08 & 8.81 \\
Warm & 2 MiB  & 6.96 & 7.14 & 7.60 & 9.70 \\
Warm & 11 MiB & 10.24 & 10.89 & 11.56 & 12.88 \\
Warm & 12 MiB & 11.53 & 11.18 & 11.56 & 13.90 \\
Warm & 13 MiB & 10.79 & 10.80 & 12.81 & 14.38 \\
\midrule
Cold & 0 MiB  & 8.54 & 9.47 & 9.41 & 15.03 \\
Cold & 1 MiB  & 8.39 & 10.28 & 12.64 & 16.54 \\
Cold & 2 MiB  & 10.49 & 10.83 & 14.58 & 17.90 \\
Cold & 11 MiB & 15.64 & 17.56 & 18.67 & 23.08 \\
Cold & 12 MiB & 17.75 & 20.16 & 19.07 & 27.73 \\
Cold & 13 MiB & 19.32 & 19.10 & 19.80 & 26.46 \\
\bottomrule
\end{tabular}
\end{table}

\paragraph{Per-stage tool contention factors.}
Compile-contention calibration executes a disjoint GoogleTest translation unit on each cloud host across three repeats per width.
Singleton runs use \texttt{-O0}, whereas wider trials alternate \texttt{-O0} and \texttt{-Og} to mirror realistic multi-candidate builds; the normalized ratios capture combined compiler-flag and host-contention effects.
The planner applies a monotone envelope of these ratios (Table~\ref{tab:supp-width}) when pricing concurrent execution across the four host slots.

\begin{table}[t]
\centering
\caption{Normalized tool batch service time relative to a width-one run on the same stateful stage. Width-six trials characterize load above the four-slot scheduler limit.}
\label{tab:supp-width}
\begin{tabular}{lrrrrr}
\toprule
Stage & 1 & 2 & 3 & 4 & 6 \\
\midrule
\CompileWidthRows
\bottomrule
\end{tabular}
\end{table}

\paragraph{Cross-host VPC transfer path.}
Link calibration streams stopped, digest-verified checkpoints between the two cloud hosts and verifies tool resumption on the receiver, collecting ten bidirectional samples per payload size and ancestry mode.
\emph{Full} transfers carry both ancestry and private state; \emph{private} transfers omit ancestry already persisted on the receiver (measured at matched total request sizes).
Table~\ref{tab:supp-link} contrasts the per-call container-invocation baseline against \system's persistent Unix-socket broker: eliminating per-request container spawns reduces the fitted fixed overhead from 175.61\,ms to 28.95\,ms, yielding the planner's linear model ($\alpha=28.95$\,ms, $\beta=254.71$\,MiB/s).

\begin{table}[t]
\centering
\caption{Median VPC checkpoint transfer latency (ms) by application payload size (MiB), comparing per-call container invocation against the persistent Unix-socket broker.}
\label{tab:supp-link}
\begin{tabular}{rrrrr}
\toprule
& \multicolumn{2}{c}{Per-call invocation} & \multicolumn{2}{c}{Persistent broker} \\
\cmidrule(lr){2-3}\cmidrule(lr){4-5}
Size & Full & Private & Full & Private \\
\midrule
\LinkRows
\bottomrule
\end{tabular}
\end{table}

\small
\section{Placement and Admission Details}
\label{sup:algorithms}

\subsection{Batch Scoring and Parent Transfers}
For each candidate host placement, branches assigned to host $h$ are ordered by predicted request offset and branch identifier, then greedily partitioned into execution batches constrained by slot width, host snapshot budget $B_h$, and consecutive-stage overlap.
Each batch starts no earlier than its latest forecast arrival and the previous batch's completion.
When carried-over warm branches overflow $B_h$, the cost model evicts earlier warm branches in batch order and charges their checkpoint write-backs.
Batch read latency is interpolated from pooled disk curves using batch width, maximum branch private size, and missing ancestor bytes; tool service time scales stage priors by Table~\ref{tab:supp-width} over the two-stage lookahead horizon.

The outer placement objective (Equation~(2) of the main paper) first favors full-group residency within $B_h$, then minimizes peak makespan across hosts plus serialized remote parent copy times, followed by total copied bytes, total write-back time, peak host branch count, and deterministic spread balance.
Each unique $(\text{parent}, \text{destination})$ pair is charged once regardless of how many descendants use it on that host.
During execution, the coordinator checkpoints retained parents, completes distinct parent copies, derives children in parallel across hosts while serializing same-host publication, and retires parent scenes only after all descendant registrations succeed.

\subsection{Receiving-Lease Protocol and Race Study}
A cold, backed branch becomes eligible for demand migration when its source host is memory-blocked and live pressure snapshots project a remote completion advantage exceeding the hysteresis margin.
Before sending any checkpoint bytes, the coordinator requests a receiving lease on the destination.
Under its scheduler lock, the destination checks scene identifiers, registered footprints, active slots, and available budget—optionally pinning one checkpoint-backed idle warm branch as a reclaimable victim while preserving existing rights for all earlier demands.
The coordinator assigns the lease duration in milliseconds as
\[
  \min\!\big(15000,\max(750,\lceil 4T_{\rm copy}+250\rceil)\big),
\]
where $T_{\rm copy}$ is the estimated transfer time in milliseconds.
Duplicate reservations with identical keys are idempotent.
Authenticated snapshot receipt moves the lease to \texttt{staged}; commit atomically attaches the pending demand under lock and transfers the victim's eviction lane directly to the incoming restore.
If cancellation, timeout, or an ambiguous acknowledgment occurs, the coordinator resolves terminal ownership via an atomic cancel handler before falling back to local execution.

\begin{figure}[t]
  \centering
  \includegraphics[width=\columnwidth]{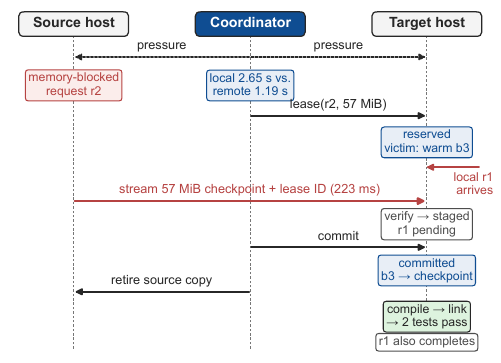}
  \Description{The coordinator reserves target capacity for the incoming demand. A local competitor arrives before the 57 MiB copy and stays pending through staging. The destination commits the migration. The migrated descendant passes two tests and the local competitor also completes.}
  \caption{Directed competing-arrival test. The source and target projections in the diagram are planner outputs; the checkpoint stream completes in 223\,ms as observed by the coordinator.}
  \label{fig:supp-lease}
\end{figure}

\paragraph{Targeted contention race.}
Figure~\ref{fig:supp-lease} and Table~\ref{tab:supp-lease} detail the observed execution order in the directed two-node race.
While the source executes a build under memory pressure, the destination grants a lease against an idle warm victim; a competing local request is then injected on the destination before the 57~MiB checkpoint (40~MiB ancestry, 17~MiB private state) streams over the VPC in 222.99\,ms (220.03\,ms observed by the source Go handler).
The competing request remains pending throughout staging, the migrated branch compiles and passes two GoogleTest cases with preserved artifact digests, and the local competitor completes immediately afterward.

\paragraph{Staged-copy ablation.}
On the ten-task GoogleTest cohort, comparing \system against an unleased staged-copy baseline (\textsc{Unleased}) isolates pre-transfer destination checking: \textsc{Unleased} copies a 57~MiB snapshot across the VPC before destination pressure rechecking rejects the move, whereas \system declines its candidate prior to transfer after detecting an earlier pending restore at the destination.
The two events occur on different stages and branches of the parameterized task; both arms complete all winners with zero committed demand migrations, yielding P95s of 14.01\,s (\system) vs.\ 14.20\,s (\textsc{Unleased}, paired interval $[-0.181,+0.009]$\,s) and a paired byte difference of $-79.0$~MiB ($[-237.0,+0.02]$~MiB).

\begin{table}[t]
\centering
\caption{Observed state progression in the targeted 72~MiB receiving-lease race. A competing local request arrives immediately after lease reservation and before byte transmission.}
\label{tab:supp-lease}
\begin{tabular}{lll}
\toprule
Observation & Lease state & Local competitor \\
\midrule
Before transfer & Reserved & Pending \\
After import & Staged & Pending \\
After commit & Committed & Completion verified \\
\bottomrule
\end{tabular}
\end{table}

\section{Additional Evaluation Data}
\label{sup:performance}

\begin{table*}[t]
\centering
\caption{GoogleTest budget sensitivity for \layoutpolicy and matched controls across 40--88~MiB per host. Each cell reports P50~(s), P95~(s), and device writes plus VPC bytes~(MiB).}
\label{tab:supp-budget}
\begin{tabular}{rrcccc}
\toprule
Budget (MiB) & Tasks & \layoutpolicy & Fixed spread & \sharedaffinity & Ancestor-LRU \\
\midrule
\BudgetRows
\bottomrule
\end{tabular}
\end{table*}

\begin{table}[t]
\centering
\caption{Paired differences (\layoutpolicy minus \textsc{Fixed spread}) and 95\% bootstrap intervals by budget.}
\label{tab:supp-budget-ci}
\small
\begin{tabular}{rrr}
\toprule
MiB & P95 (s) & Writes + VPC (MiB) \\
\midrule
\BudgetPairedRows
\bottomrule
\end{tabular}
\end{table}

\begin{table}[t]
\centering
\caption{Compiler write-avoidance ablation at 72~MiB per host on ten GoogleTest tasks under identical placement and runtime.}
\label{tab:supp-pipe}
\begin{tabular}{lrr}
\toprule
Metric & \texttt{-pipe} off & \texttt{-pipe} on \\
\midrule
Device writes (MiB) & 1,867.45 & 1,441.44 \\
VPC request body (MiB) & 49.00 & 49.00 \\
Combined bytes (MiB) & 1,916.46 & 1,490.45 \\
Task P95 (s) & 14.93 & 14.43 \\
\bottomrule
\end{tabular}
\end{table}

\paragraph{Budget sensitivity and compiler write ablations.}
Tables~\ref{tab:supp-budget} and~\ref{tab:supp-budget-ci} report the four-budget GoogleTest sweep. \layoutpolicy uses contention-aware placement and checks demand pressure without the receiving lease. It commits zero demand migrations across the sweep.
The 40 and 56~MiB arms evaluate the nine tasks whose branch footprints fit within those budgets, whereas 72 and 88~MiB evaluate all ten GoogleTest tasks.
Across every budget, contention-aware placement achieves strictly negative byte-difference intervals relative to \textsc{Fixed spread} ($-4.8\%$ to $-12.0\%$), peaking at $-1.01$\,s P95 and $-179.1$~MiB at 56~MiB.
Table~\ref{tab:supp-pipe} isolates the GCC \texttt{-pipe} flag on the ten-task 72~MiB GoogleTest cohort: piping assembly directly to the assembler eliminates transient intermediate files on OverlayFS and cuts device writes by 22.8\% while preserving identical VPC traffic and artifact digests.

\begin{table}[t]
\centering
\caption{Main-cohort paired differences (\system minus each control) with 95\% bootstrap intervals at 72~MiB. SA denotes the \sharedaffinity ablation and AL denotes \textsc{Ancestor-LRU}. Bytes combine device writes and VPC traffic.}
\label{tab:supp-main-ci}
\small
\setlength{\tabcolsep}{3pt}
\begin{tabular}{@{}lrr@{}}
\toprule
Baseline & Task P95 (s) & Bytes (MiB) \\
\midrule
\MainPairedRows
\bottomrule
\end{tabular}
\end{table}

\paragraph{Per-family and per-task main results.}
Table~\ref{tab:supp-main-ci} reports complete stratified bootstrap intervals for the 40-task evaluation, and Table~\ref{tab:supp-tasks} lists all 40 matched winner completion times across both timing modes.
Table~\ref{tab:supp-family-recorded} complements the live-GPU family breakdown in the main paper. Both timing regimes use identical parent placements within each policy, and each has zero committed demand migrations.
The P95 of the pooled cohort is an order statistic across all 40 tasks, whereas each reported family P95 is the maximum within that family.

\begin{table*}[t]
\centering
\caption{Recorded timing by task family. The retained parent--destination pairs are identical to those under live timing.}
\label{tab:supp-family-recorded}
\begin{tabular}{lrrrrr}
\toprule
& & \multicolumn{2}{c}{Within-family P95 (s)} & \multicolumn{2}{c}{Total (MiB)} \\
\cmidrule(lr){3-4}\cmidrule(lr){5-6}
Family & Tasks & \system & Fixed spread & \system & Fixed spread \\
\midrule
GoogleTest      & 10 & 14.01 & 13.64 & 1,490.42 & 1,636.73 \\
\texttt{mpmath} & 14 & 8.79  & 8.84  & 194.28   & 244.78 \\
NetworkX        & 12 & 1.64  & 1.63  & 612.33   & 654.68 \\
Git             & 4  & 0.81  & 0.80  & 61.29    & 71.35 \\
\bottomrule
\end{tabular}
\end{table*}

\paragraph{Leave-one-out sensitivity at 72~MiB.}
We omit the heavy value-parameterized GoogleTest task from both arms.
Relative to \textsc{Fixed spread}, the recorded P95 difference remains $-0.887$\,s (paired 95\% CI $[-0.887,+0.025]$), and the live difference remains $-0.766$\,s (CI $[-0.766,+0.034]$).
The recorded byte difference is $-245.0$~MiB (CI $[-291.8,-203.5]$). The live byte difference is $-248.4$~MiB (CI $[-288.4,-212.5]$).
Across all 40 single-task omissions (keeping nearest-rank P95 at rank~38, shifting from the third- to the second-slowest task), recorded P95 differences range from $-0.887$ to $-0.047$\,s and remain negative in 40/40 subsets, whereas live P95 differences range from $-0.766$ to $+0.034$\,s and are negative in 2/40 subsets.

\paragraph{Planner scale and control-plane timing.}
Table~\ref{tab:supp-planner} reports the full synthetic placement grid evaluated across eight arrival and footprint patterns under four I/O slots and a 72~MiB host budget, reusing the service and link priors from the GoogleTest study.
Each cell pools three batches of 50 planner calls under pinned CPU affinity, excluding input construction, model fitting, and output validation from the timed loop.
For the Go control-plane lifecycle study, clients reuse persistent HTTP/1.1 connections with 1\,ms state-polling sleeps across three fresh Go/broker pairs per concurrency level; controller CPU integrates process user and system ticks, while peak RSS spans startup through teardown.
Table~\ref{tab:supp-lifecycle} summarizes the baseline client-first scene ordering; swapping identifier prefixes to round-first (preserving key length across 160 cycles/trial) lowers throughput modestly at 16 and 32 clients (32.52 and 33.04 vs.\ 36.83 and 35.41~cycles/s, as the 32-client load generator saturates roughly 95\% of its pinned core) while compressing the queueing P99 reported in Figure~\ref{fig:overhead}a.

\begin{table*}[t]
\centering
\caption{Local coordinator planner P50/P99 wall time (ms), 150 calls per cell. Bold cells enumerate all candidate assignments. Other cells score three candidates. Hosts are modeled inputs.}
\label{tab:supp-planner}
\begin{tabular}{rrrrr}
\toprule
Branches & 2 hosts & 4 hosts & 8 hosts & 16 hosts \\
\midrule
4  & \textbf{0.639 / 0.757} & \textbf{1.929 / 2.086} & \textbf{28.794 / 30.905} & 0.153 / 0.262 \\
8  & \textbf{18.900 / 21.410} & 0.396 / 0.518 & 0.356 / 0.392 & 0.396 / 0.665 \\
16 & 0.907 / 0.987 & 0.827 / 0.975 & 0.821 / 0.929 & 0.719 / 0.932 \\
32 & 1.817 / 2.351 & 1.738 / 2.317 & 1.759 / 2.360 & 1.809 / 1.987 \\
64 & 3.735 / 4.368 & 3.596 / 4.176 & 3.667 / 3.931 & 3.820 / 5.962 \\
\bottomrule
\end{tabular}
\end{table*}

\begin{table}[t]
\centering
\caption{Client-first scene lifecycle throughput, Go CPU as a percentage of one core, and end-to-end P50/P99. Each row summarizes 480 fork-and-cancel lifecycles.}
\label{tab:supp-lifecycle}
\begin{tabular}{rrrr}
\toprule
Clients & Cycles/s & Go CPU (\%) & P50/P99 (ms) \\
\midrule
1  & 33.5 & 10.1 & 29.5/43.0 \\
4  & 37.5 & 23.7 & 104.2/138.6 \\
16 & 36.8 & 36.5 & 107.2/3,377.5 \\
32 & 35.4 & 41.8 & 113.7/3,898.7 \\
\bottomrule
\end{tabular}
\end{table}

\section{Reproduction and Validation}
\label{sup:reproduction}

\paragraph{Experimental setup.}
Both cloud hosts run the identical Go control plane, persistent Unix-socket broker, and pinned worker container image configured with 72~MiB of managed snapshot residency, four execution slots, 12 logical CPUs, an 8~GiB cgroup limit, and \texttt{FORKTIDE\_BUILD\_PIPE=1}.
Source, corpus, test-input, and binary hashes are matched across nodes prior to execution, and every run records per-stage tool timings, cgroup device counters, network byte counts, and output artifact digests.

\paragraph{Causal timing and paired analysis.}
All four policies evaluate identical frozen GoogleTest and Python/Git cohorts calibrated exclusively from their respective disjoint training tasks.
The coordinator anchors each subsequent event to actual predecessor tool completion: recorded timing enforces prescribed offsets after that anchor, whereas live timing issues an SSE request to the GPU inference server and verifies strict causal ordering (stream start $\le$ stream end $<$ tool submission, and child streams following the second-stage barrier).
Device writes sum worker cgroup deltas across both nodes, and VPC bytes sum application request bodies once per copy.
Stratified bootstrap resampling draws 2,000 task-paired samples (fixed seed~42) within the four task families while holding family counts constant, computing matched differences on identical resampled task indices.

\paragraph{Observed SSE request latencies.}
Across the 3,409 completed SSE requests, client-observed first-token delay has P50/P95 277.5/563.3\,ms, and complete-stream elapsed time has P50/P95 410.6/699.9\,ms with a maximum of 1,107.8\,ms.
At most six client request intervals overlap within a task across two continuous-batching model slots.
Larger models or unconstrained autonomous tool choices may alter both the duration and ordering of release events.

\paragraph{Local overlapping-task setup.}
The two-task concurrency mix pairs the GoogleTest value-parameterized unit with the \texttt{mpmath} elliptic suite, and the four-task mix adds the GoogleTest type-parameterized unit and \texttt{mpmath} quadrature suite.
Prior to each timed batch, an untimed 32~MiB \texttt{O\_DIRECT} probe validates the 64~MiB/s read cap and worker cgroup accounting, while an isolated bridge shapes inter-worker snapshot transfers without intercepting host--Go control traffic or local Unix-socket broker calls.
To confirm genuine cross-task execution concurrency on individual workers, active tool owners are sampled roughly every 50~ms; matched policy arms share identical Go status-polling intervals within each tier (10\,ms for two-task runs; 75\,ms for four-task runs to avoid ephemeral port exhaustion under short-lived polling sockets).
Verification enforces artifact-digest continuity along the compile--link--test pipeline, accounts wire bytes once per snapshot request body, and measures device writes from whole-batch worker cgroup deltas.

\paragraph{Longer live generation.}
The longer-decode cohort pairs the GoogleTest value-parameterized unit, \texttt{mpmath} floating-point suite, NetworkX DAG suite, and Git example edit across fresh workers prewarmed identically across all four action types.
Inference runs quantized Qwen2.5-Coder-3B-Instruct (37 layers offloaded via Vulkan on llama.cpp~b6800 across two continuously batched loopback slots) under an extended JSON schema requiring at least a 780-character justification capped at 320 tokens; tool dispatch proceeds only after validated stream completion under a matched 25\,ms coordinator poll interval.
Table~\ref{tab:supp-long-inference} disaggregates per-task completion times and combined byte counts independently of the 40-task cloud study.
Across both arms, GoogleTest passes all 85 unit tests with identical compiled-object and linked-binary SHA-256 chain verification (raw XML checksums embed per-run timings), and all Python and Git tasks preserve identical output-verifier digests.

\begin{table}[H]
\centering
\setlength{\tabcolsep}{4pt}
\caption{Per-task winner times and traffic under longer live inference. MiB sums device writes and peer snapshot traffic. SSE counts completed streams.}
\label{tab:supp-long-inference}
\begin{tabular}{@{}lrrrrrr@{}}
\toprule
& \multicolumn{3}{c}{Fixed spread} & \multicolumn{3}{c}{\system} \\
\cmidrule(lr){2-4}\cmidrule(lr){5-7}
Task & Time (s) & MiB & SSE & Time (s) & MiB & SSE \\
\midrule
GoogleTest & 40.37 & 97.94 & 19 & 43.43 & 86.22 & 19 \\
\texttt{mpmath}  & 29.10 & 11.03 & 22 & 29.30 & 6.67  & 22 \\
NetworkX                    & 32.26 & 14.31 & 21 & 34.88 & 10.07 & 24 \\
Git                & 33.03 & 17.18 & 24 & 32.92 & 13.20 & 24 \\
\bottomrule
\end{tabular}
\end{table}

\onecolumn
\normalsize
\begin{table}[H]
\centering
\caption{Verified winner completion times (s) for all 40 tasks at 72~MiB per host. FT is \system, FS is \textsc{Fixed spread}, SA is the \sharedaffinity ablation, and AL is \textsc{Ancestor-LRU}.}
\label{tab:supp-tasks}
\begin{tabular}{lrrrrrrrr}
\toprule
& \multicolumn{4}{c}{Recorded timing} & \multicolumn{4}{c}{Live GPU timing} \\
\cmidrule(lr){2-5}\cmidrule(lr){6-9}
Task & FT & FS & SA & AL & FT & FS & SA & AL \\
\TaskRows
\bottomrule
\end{tabular}
\end{table}

\end{document}